\documentclass[10pt,letterpaper]{article}

\usepackage[top=0.80in, bottom=0.80in, left=0.85in, right=0.85in]{geometry}
\usepackage[utf8]{inputenc}
\usepackage[T1]{fontenc}
\usepackage{tgheros}

\usepackage{microtype}
\usepackage{amsmath,amssymb,amsfonts}
\usepackage{graphicx}
\usepackage{booktabs}
\usepackage{tabularx}
\usepackage{multirow}
\usepackage{xcolor}
\usepackage{float}
\usepackage[font=small,labelfont=bf,labelsep=period]{caption}
\usepackage[numbers,sort&compress]{natbib}
\usepackage[colorlinks=true,linkcolor=arxivnavy,citecolor=arxivnavy,urlcolor=arxivnavy]{hyperref}
\usepackage{enumitem}
\usepackage{tcolorbox}
\usepackage{xspace}
\xspaceaddexceptions{'}
\newcommand{\sysname}{\textbf{AInur}\xspace}

\definecolor{arxivnavy}{HTML}{16324F}
\definecolor{arxivslate}{HTML}{334155}
\definecolor{arxivrule}{HTML}{1E293B}
\definecolor{arxivbg}{HTML}{F8FAFC}

\makeatletter
\renewcommand\section{\@startsection{section}{1}{\z@}{-8.5pt plus -2pt minus -2pt}{3pt plus 1pt}{\large\bfseries\color{arxivnavy}}}
\renewcommand\subsection{\@startsection{subsection}{2}{\z@}{-6pt plus -1.5pt minus -1pt}{2pt plus 1pt}{\normalsize\bfseries\color{arxivslate}}}
\renewcommand\subsubsection{\@startsection{subsubsection}{3}{\z@}{-4pt plus -1pt minus -1pt}{1.5pt plus 0.5pt}{\small\bfseries\color{arxivslate}}}
\makeatother

\setlist[itemize]{leftmargin=1.2em, itemsep=1.2pt, topsep=1.5pt, parsep=0pt}
\setlist[enumerate]{leftmargin=1.3em, itemsep=1.2pt, topsep=1.5pt, parsep=0pt}

\begin{document}

\begin{center}
  {\color{arxivrule}\rule{\linewidth}{2.2pt}}\\[6pt]
  {\Large\bfseries\color{arxivnavy} \sysname: Planetary-Scale Societal Simulation\\[2pt]
  Without Per-Agent LLMs}\\[5pt]
  {\color{arxivrule}\rule{\linewidth}{0.9pt}}\\[7pt]
  {\normalsize\textbf{Sanjay Das, Ethan Seefried, Tirthankar Ghosal}}\\[2pt]
  {\small Oak Ridge National Laboratory, TN, USA}
\end{center}
\vspace{-4pt}

\begin{abstract}
\vspace{-4pt}
\noindent Artificial Intelligence (AI) has advanced rapidly in reasoning and scientific simulation, yet modeling population-scale crises without distortion or extreme compute remains a fundamental challenge. Existing societal simulators force an unfavorable trade-off: large language model (LLM) agent swarms drift toward polite consensus or alarmist persona echoes while requiring multi-GPU clusters, whereas classical differential equations average away local contact networks, income disparities, and sudden tipping points. We present \sysname, a dual-layer differentiable agent-based simulator so agencies can rehearse high-stakes policy interventions before real communities bear the consequences. Rather than embedding an LLM inside every simulated citizen, \sysname places AI where it excels: end-to-end differentiable learning inside a five-scale mechanistic simulator with user-configurable state precision (\texttt{float32} continuous states up to $10^6$, 8-bit bitfields at $10^9$, and 2-bit discrete percolation up to \textbf{10 billion people} on one workstation), paired with an isolated outer-loop LLM overseer behind a de-identification barrier that diagnoses missing mechanisms, parses anonymized policy text, and synthesizes equity-checked interventions. Across eight historical societies, \sysname cuts holdout error by \textbf{30.4\%--73.5\%} against 12 statistical and shock-matched ML baselines (\textbf{18.5\%--54.6\%} strictly shock-blind), tracks 2025 transit recovery within \textbf{0.98\%}, scores \textbf{62.27} Brier Index on ForecastBench via its macro/panel forecaster without LLM inference, and ranks \textbf{\#1 among non-pretrained models} on the 33-task \texttt{fev-bench} societal suite. Composing cross-sector shocks reproduces compound disaster mortality (\textbf{$r=0.94$--$0.98$}) while exposing low-income equity traps, predicts 24-nation carbon-tax survival at \textbf{95.8\%--100\%} vs.\ \textbf{70.8\%} for neutral-persona LLM swarms, lifts live LLM crisis response across 13 worlds from \textbf{34.6\% to 92.3\%} with \textbf{0\% backfires}, and solves a permuted 16-lever 20,000-agent crisis at \textbf{100\%} safety (\textbf{60\%} sparse MED) vs.\ \textbf{0\%} for pure LLMs and \textbf{6.7\%} for non-LLM optimizers.
\end{abstract}
\vspace{-4pt}

\section{Introduction}
\label{sec:intro}

Artificial intelligence is rapidly reshaping science, engineering, and everyday decision-making, with autonomous AI agents advancing at an unprecedented pace. Yet as societies confront tightly coupled crises, modeling how real populations respond remains a fundamental challenge for AI. An infectious disease can erupt through crowded transit hubs even when national averages look safe \cite{pastorsatorras2001epidemic}; a winter freeze can knock out power, disrupt drinking water, and put low-income families at fatal risk \cite{busby2021cascading}; and a poorly structured fuel tax can trigger protests and repeal long before lowering emissions \cite{carattini2018overcoming,klenert2018making}. For AI simulation to genuinely serve society, planners need tools that answer two practical questions before acting: (1)~\emph{how a shock will ripple across neighborhoods and income groups}, with honest uncertainty, and (2)~\emph{which focused, fair action protects the public} (especially the poorest households) without causing evasion or backlash (minimum-effective-dose, or MED, policy synthesis).

Current simulators struggle to support these decisions because they split into two camps with opposite limitations. \emph{LLM-driven agent swarms}, such as Generative Agents \cite{park2023generative}, OASIS \cite{yang2024oasis}, AgentSociety \cite{piao2025agentsociety}, and Light Society \cite{lightsociety2025}, place a language model inside every simulated person. Because text-trained models express sympathy or compliance at zero personal cost, simulated crowds overpredict costly action (the ``say--do gap''), drift toward polite agreement under alignment tuning, lose long-term habit memory, cannot be calibrated with gradients, and need multi-GPU clusters or steep API budgets at scale. Conversely, \emph{mechanistic and differentiable agent-based models (ABMs)}, including Artificial Anasazi \cite{axtell2002population,janssen2009understanding}, DAEDALUS \cite{haw2022optimizing}, GradABM \cite{chopra2023differentiable}, and AgentTorch \cite{chopra2024limits}, obey conservation laws and allow gradient calibration, yet usually model one sector at a time, omit human reactions such as resentment of mandates \cite{brehm1966theory}, silent conformity \cite{kuran1995private}, or informal community norms \cite{ostrom1990governing}, and lack a diagnostic layer to spot missing mechanisms or test policies against real-world workarounds.

\begin{figure}[t]
  \centering
  \includegraphics[width=0.96\textwidth]{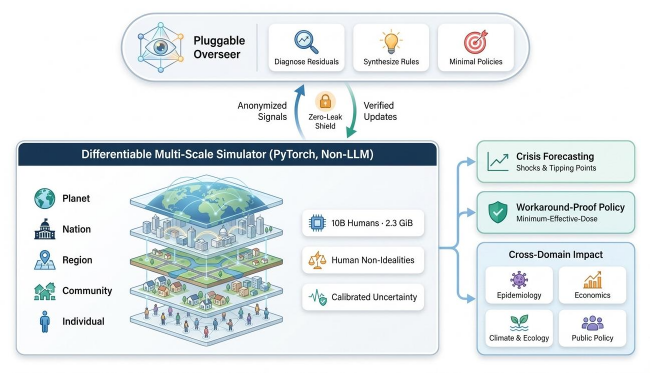}
  \vspace{-4pt}
  \caption{\textbf{Overview of the \sysname dual-layer architecture.} \sysname separates a differentiable, non-LLM multi-scale agent simulator (bottom left; coupling individual, community, 100,000-region, national, and planetary scales with explicit behavioral non-idealities and conformal uncertainty) from a pluggable diagnostic overseer (top) isolated behind a zero-leak de-identification barrier. The overseer diagnoses residual mismatch, proposes BIC-vetted symbolic updates, and certifies sparse, equity-audited policies (right).}
  \label{fig:arch}
  \vspace{-6pt}
\end{figure}

Our approach starts from a clean division of labor for how AI is used in societal modeling: instead of using language models to imitate individual citizens, \sysname deploys AI in three complementary roles (Fig.~\ref{fig:arch}): (i)~end-to-end differentiable gradient learning inside a fast, five-scale mechanistic population engine with adaptive split-conformal uncertainty \cite{gibbs2021adaptive}; (ii)~an isolated outer-loop LLM overseer behind a zero-leak de-identification barrier that diagnoses residual mismatch, proposes BIC-vetted symbolic updates, and synthesizes equity-checked policies; and (iii)~blinded LLM interpretation of real-world statutory text to extract structured behavioral salience parameters. Our main contributions are:

\begin{itemize}
  \item \textbf{A Dual-Layer Hierarchical Societal Simulator for Safe, Equitable Policy:} We separate a differentiable, five-scale population simulator from an isolated zero-leak diagnostic overseer so policy teams can rehearse high-stakes decisions without per-agent LLM bias or harmful backfires (lifting 13-world live crisis success from 34.6\% to 92.3\% with 0\% backfires, and solving a permuted 16-lever 20,000-agent crisis at 100\% safety / 60\% sparse MED vs.\ 0\% pure LLM and 6.7\% non-LLM search; Section~\ref{sec:exp_overseer}).
  \item \textbf{Accessible Planetary-Scale Foresight Without Supercomputers:} We enable heterogeneous full-Earth (10-billion-person) simulation with exact 16-bit transition thresholds on a single workstation, exposing aggregate ODE blind spots while benchmarking transparently against degree-stratified mean-field ODEs (Section~\ref{sec:exp_planetary}).
  \item \textbf{Reliable Multi-Century, Spatial, and Prospective Forecasting with Honest Warnings:} We pair differentiable calibration with adaptive uncertainty intervals and automated regime-shift alarms to prevent overconfident forecasts in volatile settings (30.4\%--73.5\% lower holdout error under shock-matched evaluation, 18.5\%--54.6\% strictly shock-blind, and 62.27 ForecastBench Brier Index; Section~\ref{sec:exp_forecast}).
  \item \textbf{Simulating Compound Disasters and Fair Climate Policy:} We introduce modular cross-sector crisis composition and equity-focused safety certificates so utilities and governments can protect vulnerable communities and design durable climate policies ($r=0.94$--$0.98$ unseen compound disaster mortality; 95.8\%--100\% carbon-tax survival vs.\ 70.8\% for neutral-persona LLM swarms; Sections~\ref{sec:exp_disasters}--\ref{sec:exp_planetary}).
\end{itemize}

\textbf{Paper Organization.} Section~\ref{sec:related} situates \sysname against per-agent LLM swarms, differentiable ABMs, and statistical forecasters. Section~\ref{sec:prelim} defines the multi-scale notation and policy-safety objectives, and Section~\ref{sec:method} details \sysname's differentiable behavioral engine, zero-leak outer overseer, and compact planetary packing. Section~\ref{sec:experiments} evaluates \sysname across historical, spatial, compound-disaster, planetary, carbon-policy, and live-overseer benchmarks, and Section~\ref{sec:conclusion} discusses limitations, responsible use, and societal impact (with full tables, ablations, and audit trails in Appendices~\ref{app:ml}--\ref{app:compute}).

\section{Related Work}
\label{sec:related}

\textbf{LLM-Driven Social Simulators.} Generative Agents \cite{park2023generative} ($N=25$), AgentSociety \cite{piao2025agentsociety} ($N=10^4+$), OASIS \cite{yang2024oasis} ($N=10^6$), and Light Society \cite{lightsociety2025} ($N=10^9$ via distilled LLMs on multi-GPU clusters) instantiate neural dialogue models inside each simulated person. While expressive for open-ended conversation, per-agent LLMs suffer from alignment sycophancy, gaps between speech and costly action, non-differentiability, and heavy multi-node compute costs. \sysname removes LLMs entirely from microscopic state transitions while preserving their diagnostic and statutory-reading strengths behind a zero-leak outer barrier.

\textbf{Differentiable and Mechanistic ABMs.} Foundational ABMs (Schelling \cite{schelling1971dynamic}, Sugarscape \cite{epstein1996growing}, Axelrod \cite{axelrod1997dissemination}, Helbing \cite{helbing2000simulating}, El Farol \cite{arthur1994inductive}, and Artificial Anasazi \cite{axtell2002population,janssen2009understanding}) demonstrated bottom-up emergence at modest CPU scale. Differentiable frameworks including GradABM \cite{chopra2023differentiable}, AgentTorch \cite{chopra2024limits} (up to $8.4\times 10^6$ agents on one GPU), and macro-epidemiological optimizers like DAEDALUS \cite{haw2022optimizing} enabled gradient calibration, but remain predominantly single-sector without psychological reactance, composable infrastructure cascades, equity-gated minimax red-teaming, or automated structural residual diagnosis.

\textbf{Compound Risk, Behavioral Policy, and Conformal Time-Series Forecasting.} Infrastructure-cascade analyses demonstrate that power--water--health coupling drives disaster mortality \cite{busby2021cascading,fouillet2006excess}, while climate-policy studies identify perceived fairness and visible revenue recycling as decisive for durability \cite{carattini2018overcoming,klenert2018making,mildenberger2022limited}. Modern time-series architectures (e.g., DLinear \cite{zeng2023transformers}, GRUs, boosted trees) track smooth trends well yet fail across nonlinear collapses and cannot evaluate structural counterfactuals. \sysname unites mechanistic conservation with adaptive split-conformal intervals \cite{gibbs2021adaptive} and Saltelli--Jansen Sobol attribution \cite{jansen1999analysis,saltelli2010variance} (Table~\ref{tab:comparison}).

\begin{table}[t]
\centering
\caption{\textbf{Architectural positioning of \sysname against representative societal modeling paradigms.} Consolidated quantitative margins across matched benchmarks are reported in Section~\ref{sec:experiments} (Table~\ref{tab:headline}) and Appendices~\ref{app:ml}--\ref{app:limits}.}
\label{tab:comparison}
\vspace{-3pt}
\scriptsize
\setlength{\tabcolsep}{3.0pt}
\renewcommand{\arraystretch}{1.12}
\begin{tabularx}{\textwidth}{>{\raggedright\arraybackslash}p{2.35cm} >{\raggedright\arraybackslash}p{1.65cm} >{\raggedright\arraybackslash}p{1.45cm} c >{\raggedright\arraybackslash}p{1.55cm} >{\raggedright\arraybackslash}X}
\toprule
\textbf{Framework / Paradigm} & \textbf{Max Scale \& HW} & \textbf{Agent Engine} & \textbf{Diff.} & \textbf{Overseer \& Equity Cert.} & \textbf{Core Limitation Addressed by \sysname} \\
\midrule
Generative Agents \cite{park2023generative} / AgentSociety \cite{piao2025agentsociety} & $25$--$10^4$+ (API/Cluster) & Per-agent LLM & No & No & Alignment sycophancy, alarmist echo, no gradients, high per-agent API/GPU cost \\
OASIS \cite{yang2024oasis} & $10^6$ (Cluster/API) & Per-agent LLM & No & No & Per-agent LLM artifacts at scale; no mechanistic conservation or safety gating \\
Light Society \cite{lightsociety2025} & $10^9$ (Multi-GPU) & Distilled LLM & No & No & Requires multi-GPU cluster; non-differentiable; lacks equity-certified policy search \\
DAEDALUS \cite{haw2022optimizing} / Janssen \cite{janssen2009understanding} & $10^3$--ODE (CPU) & Single-sector ABM/ODE & Partial & No & Aggregate ODE blind spots on contact dispersion; single-sector without behavioral reactance \\
GradABM \cite{chopra2023differentiable} / AgentTorch \cite{chopra2024limits} & $8.4\times 10^6$ (1 GPU) & Diff.\ ABM & Yes & No & Single-domain focus; no 10B workstation packing, outer diagnostic overseer, or equity certs \\
12 Stat.\ \& Exog.-Aware ML Models & Aggregate series & Stat.\ / Neural / Tree & Yes & No & Extrapolation breakdown on regime collapses; no mechanistic counterfactuals or inequality \\
Mesa / NetLogo / AnyLogic & $10^3$--$10^5$ (CPU) & Rule ABM & No & No & Small CPU populations; derivative-free calibration stalls in high-dimensional parameter spaces \\
\midrule
\textbf{\sysname (Ours)} & \textbf{$10^{10}$ (16~GiB)} & \textbf{Diff.\ ABM + Outer LLM} & \textbf{Yes} & \textbf{Zero-leak + 4-Axis Cert.} & \textbf{Unites 10B workstation scale, differentiable calibration, polycrisis coupling, and safe oversight} \\
\bottomrule
\end{tabularx}
\vspace{-6pt}
\end{table}

\section{Preliminaries}
\label{sec:prelim}

\textbf{Five-Level Multi-Scale Hierarchy.} Real societies are nested: a household sits inside a neighborhood, a region, a nation, and an interconnected global system, where local behavior adds up to macro pressures and external shocks or public policies ripple back down. Formally, \sysname represents $N$ simulated people across these five nested scales. Each person $i$ belongs to parent administrative units $\pi(i)$, carries a dynamic state vector $x_i^{(t)}$ (such as health, financial reserves, or habit memory) and personal traits $z_i$ (daily contact rate $k_i$, income quintile, and institutional trust $\tau_i$), and interacts with neighbors $\mathcal{N}(i)$ across a sparse contact graph $W$. At each step $t$, individual states aggregate upward into regional and national summaries $\bar{X}_p^{(t)}$, while external drivers $e^{(t)}$ (such as extreme weather, price shocks, or supply disruptions) and policies $u^{(t)} \in \mathcal{U}$ act downward on the populations they affect.

\textbf{Two Linked Problems.} Planners rarely want forecasts alone; they want to know both what will happen if nothing changes and which focused action improves outcomes safely. Given past observations $\{Y^{(t)}\}_{t<t_{\text{split}}}$ and external drivers $\{e^{(t)}\}$, \sysname trains strictly before the cutoff ($t<t_{\text{split}}$) to solve two linked problems:
\begin{enumerate}
  \item \textbf{Probabilistic Forecasting Across Space and Groups:} Fit interpretable parameters $\theta$ strictly on past data to forecast future trajectories, event probabilities, or quantile distributions $\{\hat{Y}^{(t)}\}_{t\ge t_{\text{split}}}$ with calibrated uncertainty, while preserving how risk is ordered across regions (rank correlation $\rho$) and distributed across income or national groups (Gini).
  \item \textbf{Fair, Stress-Tested Policy Design (MED):} In practice, an intervention that looks effective on average can still fail if it overburdens low-income families or collapses when people work around it. Let $J(u,a;\theta)$ measure societal well-being (such as lives saved, shared resources sustained, or durable emissions cuts) under policy $u \in \mathcal{U}$ and stress or evasion scenario $a \in \mathcal{A}$ (such as extreme weather, compliance fatigue, or rule evasion), with implementation cost $\text{Cost}(u)$ and harm to the poorest 20\% of households $H_{20}(u,a)$. We seek the lowest-cost focused intervention that remains effective and equitable even under worst-case stress:
  \begin{equation}
    u^\star \;=\; \arg\min_{u \in \mathcal{U}} \;\text{Cost}(u)
    \quad\text{s.t.}\quad
    \min_{a \in \mathcal{A}} J(u, a; \theta) \ge \tau,\;\;
    \max_{a \in \mathcal{A}} H_{20}(u, a) \le \eta_{\text{eq}},\;\;
    \text{Cost}(u) \le B_{\max}.
    \label{eq:problem_med}
  \end{equation}
\end{enumerate}

\textbf{Preventing LLM Memorization and Physical Constraints.} Because pretrained LLMs may have read public history, evaluating them on named crises risks measuring recall rather than reasoning. Every diagnostic summary sent to \sysname's outer overseer therefore passes through an automated \emph{de-identification barrier} stripping place names, dates, and policy labels into opaque tokens (\texttt{ANON\_SERIES\_*}, \texttt{LEVER\_*}, normalized time $t_{\text{frac}}\in[0,1]$) with zero keyword leaks. All simulations conserve physical quantities and run on a single 16~GiB workstation.

\section{Method}
\label{sec:method}

Every high-stakes societal decision faces two linked challenges: predicting how diverse people and infrastructures respond to a shock, and selecting a fair intervention without unintended backlash. \sysname addresses both through one universal four-part architecture: (1)~a composable, differentiable multi-scale dynamics engine; (2)~domain-agnostic human-behavior primitives and scale laws; (3)~strictly pre-cutoff calibration with honest uncertainty and fail-closed zero-leak oversight; and (4)~user-configurable state precision scaling from neighborhoods to the planet.

\subsection{Universal Multi-Scale Dynamics and Cross-Sector Composition}
\label{sec:method_abm}

Societies span nested levels where individuals respond to neighbors and local conditions, those reactions aggregate into regional pressures, and infrastructure or policy changes flow back down. Crises also cross sectors; for example, extreme weather can knock out power lines, straining hospitals and family budgets at once. Formally, at each discrete step $t$, every agent $i$ updates its state vector $x_i^{(t)}$ via a differentiable mechanistic operator $F_\theta$:
\begin{equation}
  x_i^{(t+1)} \;=\; F_\theta\!\left(x_i^{(t)},\; \sum_{j \in \mathcal{N}(i)} W_{ij}\,\phi(x_j^{(t)}),\; \bar{X}_{\pi(i)}^{(t)},\; e_i^{(t)},\; u_i^{(t)};\; z_i\right),
  \label{eq:agent_update}
\end{equation}
coupling local peer interactions over contact graph $W$, parent-region summaries $\bar{X}_{\pi(i)}^{(t)}$, external drivers $e_i^{(t)}$ (such as weather, prices, or resource supply), policy levers $u_i^{(t)}$, and individual traits $z_i$ (income, contact rate, institutional trust). Implemented in vectorized PyTorch with straight-through relaxations for discrete thresholds, gradients $\nabla_\theta \mathcal{L}$ propagate end-to-end through multi-step rollouts via \texttt{torch.autograd}. Rather than writing bespoke monolithic code for coupled crises, each sector $m \in \{1,\dots,M\}$ (e.g., climate, infrastructure, public health, household economy) acts as a modular operator over a shared state dictionary $\mathcal{S}^{(t)}$, composing cleanly via $F_{\text{comp}} = F^{(M)}_{\theta_M} \circ \dots \circ F^{(1)}_{\theta_1}$. When modeling panels of linked regions or nations, a shared cross-sectional transition operator pools standardized dynamics across peers via $\bar{X}_{\pi(i)}^{(t)}$ without requiring external pretraining.

\subsection{Universal Behavioral Primitives and Scale Laws}
\label{sec:method_behavior}

Both aggregate equations and per-agent LLM swarms routinely mispredict public behavior: averages erase inequality and high-contact hubs, while text-trained chatbots tend to overstate polite compliance or amplify alarmist personas. Real populations push back against sudden coercive rules, act differently than they speak when action is costly, retain long memories of past shocks, and stay silent until enough peers mobilize. Inside $F_\theta$, \sysname captures these patterns through three reusable social-science primitives alongside two universal scale laws:
\begin{itemize}
  \item \textbf{Perceived Burden \& Psychological Reactance:} People react nonlinearly to sudden costs or mandates \cite{brehm1966theory}. Following Weber--Fechner logarithmic perception, an external policy or price shock translates nonlinearly into perceived household strain and resistance $r_i^{(t)}$, tempered by visible compensatory benefits and institutional trust (e.g., whether families visibly see a rebate offsetting higher energy or fuel bills).
  \item \textbf{Effort Barriers \& Two-Speed Memory:} Expressing support is effortless, whereas changing daily habits is costly. \sysname separates opinion from action via an explicit effort barrier, and tracks both fast attention (fading over days) and slow habit or crisis memory (persisting across years), preventing long-horizon drift and mode collapse.
  \item \textbf{Threshold Cascades \& Population-Scale Laws:} Collective action and contagion depend on dispersion and population size \cite{granovetter1978threshold,kuran1995private,ostrom1990governing}. First, when daily contacts vary widely \cite{pastorsatorras2001epidemic}, the effective outbreak threshold scales by the contact-dispersion ratio, $R_0^{\text{het}} = R_0^{\text{mean}} \cdot \mathbb{E}[k^2]/\mathbb{E}[k]$; thus a ``safe'' population average below $1.0$ can still erupt through high-contact hubs. Second, when public backlash requires a rare organizer share $q_{\text{rare}}$ to reach a minimum visible crowd $K_{\text{crit}}$, the tipping threshold sits at $N^* = K_{\text{crit}}/q_{\text{rare}}$; pilot simulations far smaller than $N^*$ systematically miss real-world backlash.
\end{itemize}

\subsection{Pre-Cutoff Calibration, Honest Uncertainty, and Fail-Closed Oversight}
\label{sec:method_loop}

A trustworthy policy simulator must learn strictly from past data, quantify its own uncertainty honestly, warn analysts when real-world regimes shift abruptly, and never allow an AI advisor to deploy an untested or regressive intervention. Strictly on pre-cutoff records ($t < t_{\text{split}}$), \sysname fits parameters via \texttt{torch.autograd} (with $L_2$ regularization toward regional priors), 16-member posterior ensembles for discrete worlds, or walk-forward stacking across mechanistic sub-models coupling nonlinear exogenous response curves (e.g., U-shaped thermal load or merit-order price curvature) with shared panel dynamics. Past walk-forward residuals drive adaptive split-conformal calibration \cite{gibbs2021adaptive}, yielding calibrated 90\% prediction intervals, binary event probabilities, and phase-aware quantile distributions ($q\in[0.1,0.9]$). Whenever live observations breach the 90\% band with $|z_t|>3$ (for instance, during an unforeseen political upheaval), \sysname raises an automatic \textbf{out-of-distribution (OOD) warning} so human analysts pause automated forecasts.

\begin{tcolorbox}[colback=arxivbg,colframe=arxivnavy,boxrule=0.7pt,left=5pt,right=5pt,top=3pt,bottom=3pt,title={\small\bfseries Algorithm 1: \sysname Closed-Loop Calibration, Discovery, and Fail-Closed Policy Design}]
\footnotesize
\textbf{Input:} Past observations $\{Y^{(t)}\}_{t<t_{\text{split}}}$, external drivers $\{e^{(t)}\}$, simulator $F_\theta$, outer overseer $\Phi$, stress scenarios $\mathcal{A}$, budget $B_{\max}$.\\
\textbf{1. Calibrate \& Bound Uncertainty:} Fit $\hat{\theta}$ strictly on $t<t_{\text{split}}$ via \texttt{autograd}, ensemble, or walk-forward stacking; calibrate conformal intervals, probabilities, or quantiles from pre-cutoff walk-forward residuals.\\
\textbf{2. De-Identify Diagnostics:} Strip place names, calendar dates, and policy labels into opaque tokens $b$ and assert zero keyword leaks.\\
\textbf{3. Vet Candidate Mechanisms (if residuals persist):} Query $\Phi(b)$ for candidate rate updates; accept a term only if it improves walk-forward predictive BIC on a held-out training window of length $n_{\text{val}}$:
\begin{equation}
  \Delta\text{BIC}_{\text{wf}} \;=\; n_{\text{val}} \ln\!\left(\text{MSE}_{\text{base}}/\text{MSE}_{\text{cand}}\right) - \Delta k \ln n_{\text{val}} \;>\; 0.
  \label{eq:bic}
\end{equation}
\textbf{4. Screen \& Fail-Closed Safety Certification:} Query $\Phi$ for candidate lever bundles $\{u_m\}$; evaluate under normal and adversarial stress $a \in \mathcal{A}$; prune redundant levers while enforcing effectiveness ($\min_a J \ge \tau$), poorest-20\% equity ($\max_a H_{20} \le \eta_{\text{eq}}$), and budget ($\text{Cost}(u) \le B_{\max}$). If no candidate clears all four gates, block deployment (fail-closed).\\
\textbf{5. Forecast \& Monitor:} Roll forward for $t \ge t_{\text{split}}$; raise \textsc{OOD\_ALARM} if $|Y^{(t)}-\hat{Y}^{(t)}|>q_{0.90}$ and $|z_t|>3$.
\end{tcolorbox}
\vspace{-2pt}

\subsection{User-Configurable State Precision: From $10^6$ to Full Earth ($10^{10}$)}
\label{sec:method_planetary}

Storing continuous attributes for 10 billion people in standard floating-point arrays would require over $40\text{ GiB}$ per variable, yet different questions need different detail: auditing low-income blackout mortality requires household finances and thermal stress, whereas global hub percolation requires discrete health and contact states across billions. \sysname therefore exposes \textbf{user-configurable three-tier state precision} on a single 16~GiB workstation: (i)~\emph{continuous \texttt{float32} tensors and sparse contact graphs} ($10^3$--$10^6$ agents) for full multi-attribute dynamics and PyTorch \texttt{autograd}; (ii)~\emph{8-bit tiled bitfields} (\texttt{uint8}, 1~byte/agent at $10^9$ in $1.0\text{ GiB}$) packing health, contact class, and mandate fatigue; and (iii)~\emph{2-bit packed discrete states} with exact 16-bit two-stage \texttt{uint8} transition thresholds and zero-byte contiguous degree strata ($\mathbb{E}[k^2]/\mathbb{E}[k]=2.40$) scaling to \textbf{8.2B} ($1.91\text{ GiB}$) and \textbf{10.0B} ($2.33\text{ GiB}$) Earth populations at $0.20$--$0.57\text{B}$ agent-steps/s (Appendix~\ref{app:planetary}). Full kernel details will accompany the public code release upon publication.

\section{Experiments}
\label{sec:experiments}

Rather than claiming isolated dominance across seven separate disciplines, we test whether one unified dual-layer architecture transfers across distinct societal failure modes, separating \emph{external real-world benchmarks} (historical panels, ForecastBench, \texttt{fev-bench}, compound disasters, and World Bank carbon regimes) from \emph{controlled causal ablations} (13 anonymized crisis worlds, 16-lever combinatorial search, and per-agent LLM swarms), organized around five questions: (\textbf{RQ1}) Does mechanistic multi-scale modeling outperform exogenous-aware ML, published ABM protocols, spatial panels, and prospective records? (\textbf{RQ2}) Does cross-domain composition capture real compound disasters and prevent hidden equity traps? (\textbf{RQ3}) Do planetary-scale ($10^9$--$10^{10}$) heterogeneity and finite-size effects overturn aggregate ODEs? (\textbf{RQ4}) Do calibrated behavioral non-idealities transfer zero-shot across domains? (\textbf{RQ5}) Does zero-leak closed-loop oversight causally eliminate live LLM policy backfires, and where do \sysname's limits lie?

\textbf{Datasets, Baselines, and Protocol.} We evaluate \sysname on \textbf{10 openly licensed empirical datasets} spanning ecological, epidemiological, economic, and infrastructure shocks (Appendix~\ref{app:data}, Table~\ref{tab:datasets}): Long House Valley (800--1350~AD) \cite{axtell2002population}, Hudson's Bay lynx--hare (1852--1934), Newfoundland Atlantic cod (1900--2010) \cite{myers1997cod}, OWID COVID-19 across 8 nations (2020--2022) \cite{mathieu2020coronavirus}, NY Fed GSCPI (2006--2026) \cite{nyfed2024gscpi}, Maddison Project 2023 GDP across 16 nations (1950--2022) \cite{bolt2024maddison}, NYC MTA transit (2020--2025), six-nation cigarette consumption (1950--2010), the 2021 Texas Winter Storm Uri \cite{busby2021cascading}, and the 2003 French heatwave \cite{fouillet2006excess}. We also test zero-shot policy survival across 24 World Bank carbon-pricing regimes \cite{worldbank2024carbon}, external forecasting on the ForecastBench Dataset half \cite{karger2025forecastbench} and all 33 societal/infrastructure tasks in \texttt{fev-bench} \cite{shchur2025fevbench}, and live crisis response across all 13 failing anonymized worlds in our 15-world registry. Across the 8 core time series (5 seeds, strict temporal splits $t<t_{\text{split}}$), we benchmark against \textbf{12 baselines}: 6 classical/nonlinear autoregressors, 3 univariate neural and tree models (DLinear \cite{zeng2023transformers}, PyTorch GRU, HistGBDT), and 3 \textbf{exogenous-aware baselines} receiving identical standardized external drivers $X_t$ (Ridge-ARX, HistGBDT-X, Residual MLP-X).

\textbf{Evaluation Metrics.} We assess performance across four dimensions, noting whether lower ($\downarrow$) or higher ($\uparrow$) is better:
\begin{itemize}
  \item \textbf{Forecast Accuracy \& Uncertainty:} Standardized \emph{Holdout RMSE} ($\downarrow$) compares errors across domains on one scale; \emph{Normalized Deviation} ($\text{ND}=\sum_t |Y_t-\hat{Y}_t|/\sum_t |Y_t|$, $\downarrow$) matches prior COVID-19 ABM benchmarks; \emph{90\% PI Coverage} (target $\ge 90\%$) checks conformal interval honesty; and \emph{Brier Score} ($\downarrow$) / ForecastBench \emph{Brier Index} ($\text{BI}\in[0,100]$, $\uparrow$) score difficulty-adjusted event probabilities.
  \item \textbf{Spatial Ordering, Inequality \& Classification:} \emph{Pearson's $r$} ($\uparrow$) tracks daily disaster surges, \emph{Spearman's $\rho$} ($\uparrow$) checks cross-country rankings, \emph{Gini Error} ($|\text{Gini}_{\text{pred}}-\text{Gini}_{\text{obs}}|$, $\downarrow$) verifies preserved spatial inequality, and \emph{Accuracy}/\emph{ROC-AUC} ($\uparrow$) score binary policy survival vs.\ repeal.
  \item \textbf{Policy Safety \& Equity:} \emph{MED / Safety Pass Rate} ($\uparrow$) tracks policies passing all four safety checks (effectiveness, bottom-20\% harm $H_{20}$, stress robustness, budget), while \emph{Backfire Rate} ($\downarrow$, target $0\%$) tracks harmful or repealed deployments alongside cumulative \emph{Attack Rate} and \emph{Excess Mortality} ($\downarrow$).
  \item \textbf{Sensitivity, Significance \& Compute:} \emph{Sobol Indices} ($S_1$ direct, $S_T$ total, $S_T-S_1$ interaction shares), \emph{Wilcoxon} and \emph{Fisher's exact $p$-values}, plus workstation \emph{peak RAM} and \emph{agent-steps/s} throughput.
\end{itemize}

\subsection{RQ1: Historical, Spatial, and Prospective Forecasting}
\label{sec:exp_forecast}

\sysname outperforms classical, neural, exogenous-aware, and frontier-LLM comparators across historical, spatial, and contamination-free prospective benchmarks (Fig.~\ref{fig:ml}, Table~\ref{tab:headline}; complete per-dataset tables and auxiliary $D=300$/DiD/borough audits in Appendices~\ref{app:ml}, \ref{app:spatial}, and \ref{app:data}):
\begin{itemize}
  \item \textbf{Multi-Society Holdout (Shock-Matched \& Strictly Shock-Blind) \& Uncertainty:} Because three real series contain major calendar shocks inside the holdout span (2021 supply-chain congestion in GSCPI, 2008/2020 crises in Maddison, and 2025 transit pricing in MTA), we audit \emph{both} fair shock-matched conditioning (giving exogenous ML baselines the identical shock calendar) and strictly shock-blind rollouts (zero post-split event indicators for any model; Appendix~\ref{app:ml}, Table~\ref{tab:ml_full}). Under \textbf{fair shock-matched evaluation}, \sysname (\textbf{0.3272} RMSE) beats all 12 baselines (paired Wilcoxon $p<0.02$): \textbf{$-30.4\%$} vs.\ Ridge-ARX+shock ($0.4701$, $7/8$, $p=0.0078$), \textbf{$-31.7\%$} vs.\ HistGBDT-X+shock ($0.4789$, $7/8$, $p=0.0078$), \textbf{$-33.6\%$} vs.\ DLinear ($0.4926$, $7/8$), \textbf{$-47.3\%$} vs.\ GRU ($0.6203$), and \textbf{$-53.1\%$} vs.\ MLP-X+shock ($0.6970$). Under \textbf{strictly shock-blind evaluation}, \sysname (\textbf{0.4015} RMSE) still significantly beats 5 of 6 modern/exogenous ML baselines (DLinear $-18.5\%$ mean / $-29.8\%$ geometric mean, $p=0.0156$; HistGBDT-X $-31.0\%$, $p=0.0078$; GRU $-35.3\%$, $p=0.0195$; MLP-X $-54.6\%$, $p=0.0039$) and cuts error by $-19.2\%$ mean / $-29.2\%$ geometric mean vs.\ Ridge-ARX ($0.4972$, $5/8$, $p=0.1914$; dropping the single GSCPI outlier yields $0.1778$ vs.\ $0.3329$, $-46.6\%$, $p=0.0547$). Adaptive split-conformal filtering raises 90\% PI coverage from $80.2\%$ to \textbf{92.4\%}.
  \item \textbf{Published ABM Protocols:} On 551-year Long House Valley \cite{janssen2009understanding} (trained $\le 1240$~AD), \sysname cuts full-record error by \textbf{56.5\%} ($50.5$ vs.\ $116.2$ households) and unseen 1245--1350~AD collapse RMSE by \textbf{58.0\%} ($102.3$ vs.\ $243.7$; Fig.~\ref{fig:ml}c). On rolling 1--4 week US COVID-19 incidence (12 origins; Fig.~\ref{fig:ml}b), \sysname reaches $\text{ND}=0.262$ (vs.\ GRU $0.284$; finer-resolution JDC-GradABM reported $0.97$ \cite{chopra2023differentiable}).
  \item \textbf{Spatial Rankings \& Inequality:} On the 8-nation COVID-19 panel (Fig.~\ref{fig:spatial_limits}a), \sysname recovers unseen country rankings ($\rho=0.714$, $p=0.047$) and cuts Gini error \textbf{$2.1\times$} vs.\ Ridge-ARX ($0.081$ vs.\ $0.169$; Pooled ODE $\rho=0.405$). On 16-nation Maddison GDP (trained 1960--1999, rolled to 2022), \sysname beats Pooled ODE on RMSE ($0.1865$ vs.\ $0.1900$) with the highest 2022 rank correlation ($\rho=0.900$, $p=2\times 10^{-6}$) and closest global Gini ($0.255$ vs.\ $0.243$).
  \item \textbf{Prospective SHA-256 Ledger, ForecastBench ($N=2{,}454$), \& \texttt{fev-bench} (33 Tasks):} Locked prior to release, \sysname forecast 2025 NYC subway recovery at \textbf{74.0\%} (90\% PI $68.8\%$--$79.2\%$) vs.\ official \textbf{75.0\%} (\textbf{0.98\% error}). On external aggregate benchmarks where individual micro-simulation is unnecessary, we evaluate \sysname's zero-pretraining \textbf{macro/panel statistical forecaster module} (without per-agent simulation; Appendix~\ref{app:data}). On the \textbf{ForecastBench Dataset half} \cite{karger2025forecastbench} (2024--2026; 0 leaks, 0 LLM calls, \$0.00; Fig.~\ref{fig:app_forecastbench}), this module scores \textbf{62.27} BI on full-horizon 2024--2025 ($N=1{,}964$; \textbf{61.78} across 3 years), beating standalone \texttt{GPT-5} ($61.3$), \texttt{Gemini-2.5-Pro} ($61.2$), \texttt{Claude-Opus-4} ($60.6$), \texttt{o3} ($60.2$), and the human public ($59.2$), and beats a live LLM by \textbf{+1.71 to +1.76 BI} post-cutoff ($N=490$, $p=0.00051$). On all \textbf{33 official \texttt{fev-bench} societal/infrastructure tasks} \cite{shchur2025fevbench} ($1.07$--$1.99\text{ s}$ median CPU runtime; Table~\ref{tab:fevbench}), it ranks \textbf{\#1 among all 12 non-pretrained models} on both the full 33-task suite (\textbf{0.291} skill vs.\ DeepAR $0.282$, Stat.\ Ensemble $0.264$, PatchTST $0.258$, CatBoost $0.233$, LightGBM $0.222$) and the 16 covariate-rich societal tasks (\textbf{0.381} vs.\ CatBoost $0.324$, PatchTST $0.317$, TFT $0.265$ at $80\times$--$9{,}347\times$ lower runtime), and beats pretrained \texttt{Chronos-Bolt} ($0.370$ vs.\ $0.354$) on the 9 known-exogenous grid/climate tasks (while pretrained TSFMs like \texttt{Chronos-3} $0.521$ lead on passive non-counterfactual forecasting).
\end{itemize}

\begin{figure}[t]
  \centering
  \includegraphics[width=0.98\textwidth]{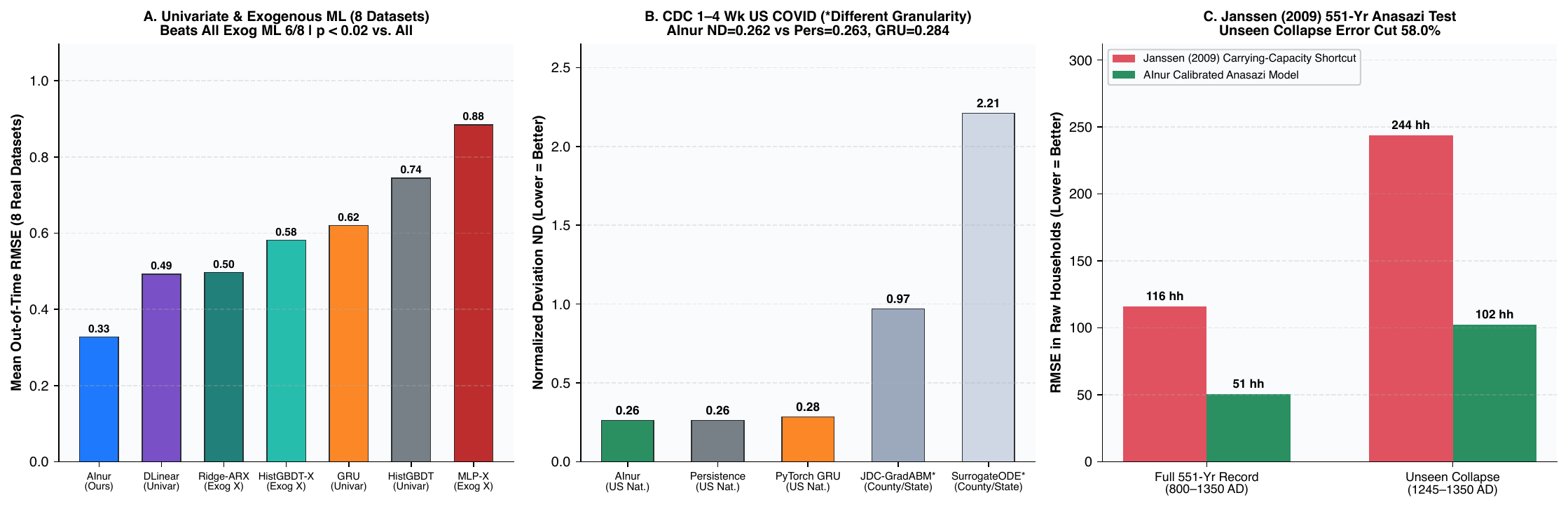}
  \vspace{-4pt}
  \caption{\textbf{Strict out-of-time forecasting vs.\ 12 ML baselines and published ABM protocols.} \textbf{a,} Mean holdout RMSE across $n=8$ datasets (5 seeds) vs.\ univariate and exogenous-aware baselines ($p<0.02$ vs.\ all 12). \textbf{b,} Rolling 1--4 week US COVID-19 ND across 12 origins with finer-granularity JDC-GradABM/SurrogateODE references (*). \textbf{c,} 551-year Long House Valley RMSE vs.\ Janssen \cite{janssen2009understanding} ($-58.0\%$ unseen collapse error).}
  \label{fig:ml}
  \vspace{-5pt}
\end{figure}

\begin{table}[t]
\centering
\caption{\textbf{Consolidated quantitative gains of \sysname across all five research questions.} Complete per-dataset, per-jurisdiction, and per-world tables are provided in Appendices~\ref{app:ml}--\ref{app:data}.}
\label{tab:headline}
\vspace{-3pt}
\scriptsize
\setlength{\tabcolsep}{3.8pt}
\begin{tabularx}{\textwidth}{l l l >{\raggedright\arraybackslash}X}
\toprule
\textbf{Benchmark Suite} & \textbf{\sysname Result} & \textbf{Strongest Comparator} & \textbf{Headline Gain / Scientific Implication} \\
\midrule
8 Historical Societies (5 seeds) & \textbf{0.3272} (0.4015 blind) & ARX+sh 0.4701 / DLinear 0.4926 & \textbf{$-30.4\%$ to $-73.5\%$} shock-matched ($p<0.02$); $-18.5\%$ to $-54.6\%$ blind \\
Long House Valley (551 yr) & \textbf{102.3 hh} unseen collapse & Janssen \cite{janssen2009understanding} 243.7 hh & \textbf{$-58.0\%$} collapse error ($-56.5\%$ full 551-yr record) \\
100-District Calib.\ ($D=300$) & \textbf{0.0068 RMSE} (0.78 s) & Derivative-free CEM 0.0339 & \textbf{$4.99\times$} lower unseen error via \texttt{torch.autograd} \\
8-Nation COVID / 16-Nation GDP & $\rho=\mathbf{0.714}$ / $\rho=\mathbf{0.900}$ & ARX Gini 0.169 / ODE 0.871 & \textbf{$2.1\times$} lower COVID Gini err (0.081); best GDP $\rho$ \& Gini \\
ForecastBench ($N=2{,}454$) & \textbf{62.27 BI} / \textbf{0.98\%} MTA & GPT-5 61.3 / Claude-4 60.6 & Macro/panel module beats standalone LLMs (\$0); \textbf{+1.76 BI} post-cutoff ($p=5\times 10^{-4}$) \\
\texttt{fev-bench} (33 Societal Tasks) & \textbf{0.291} / \textbf{0.381} cov.\ skill & DeepAR 0.282 / CatBoost 0.324 & \textbf{\#1 non-pretrained} ($1.1$--$2.0\text{ s}$ CPU); beats \texttt{Chronos-Bolt} on grid/climate \\
Texas Uri \& France 2003 & $r=\mathbf{0.98}$ TX / $r=\mathbf{0.94}$ FR & Siloed thermal 22.4 deaths & Strictly unseen TX deaths $r=0.98$ (231/246); FR RMSE 0.366k vs.\ quad 0.440k \\
1B--10B Earth Percolation & \textbf{0.26\% / 0.13\%} MED & 100-Nation ODE 0.11\% & Exact 16-bit 10B matches 4-stratum HMF ODE (\textbf{5.50\%}); \textbf{$245\times$} naive ODE gap; averts \textbf{537.3M} at 10B \\
24-Nation Carbon Transfer & \textbf{95.8\%--100\%} ($\text{AUC}=1.00$) & LOO Logit 79.2\% / Neutral Swarm 70.8\% & Weber--Fechner $\times$ visibility beats linear \& neutral LLM swarm ($p\le 0.048$) \\
13-World Live Gemini Overseer & \textbf{92.3\%} (24/26), \textbf{0\%} bf & Pure Live LLM 34.6\% (26.9\% bf) & Sim+gate eliminates backfires (0-LLM 4-eval guard also 100\%; \$0.045, 0 leaks) \\
Permuted 16-Lever (20K Agents) & \textbf{100\%} safe / \textbf{60\%} MED & Pure LLM 0\% / Non-LLM 6.7\% & Live Gemini + 20K ABM ($n=15$, shuffled IDs, 0 rules/fb): $p\le 0.0026$, 0\% bf \\
\bottomrule
\end{tabularx}
\vspace{-5pt}
\end{table}

\subsection{RQ2: Compound Disasters and Four-Axis Policy Safety Certificates}
\label{sec:exp_disasters}

\begin{figure}[t]
  \centering
  \includegraphics[width=0.98\textwidth]{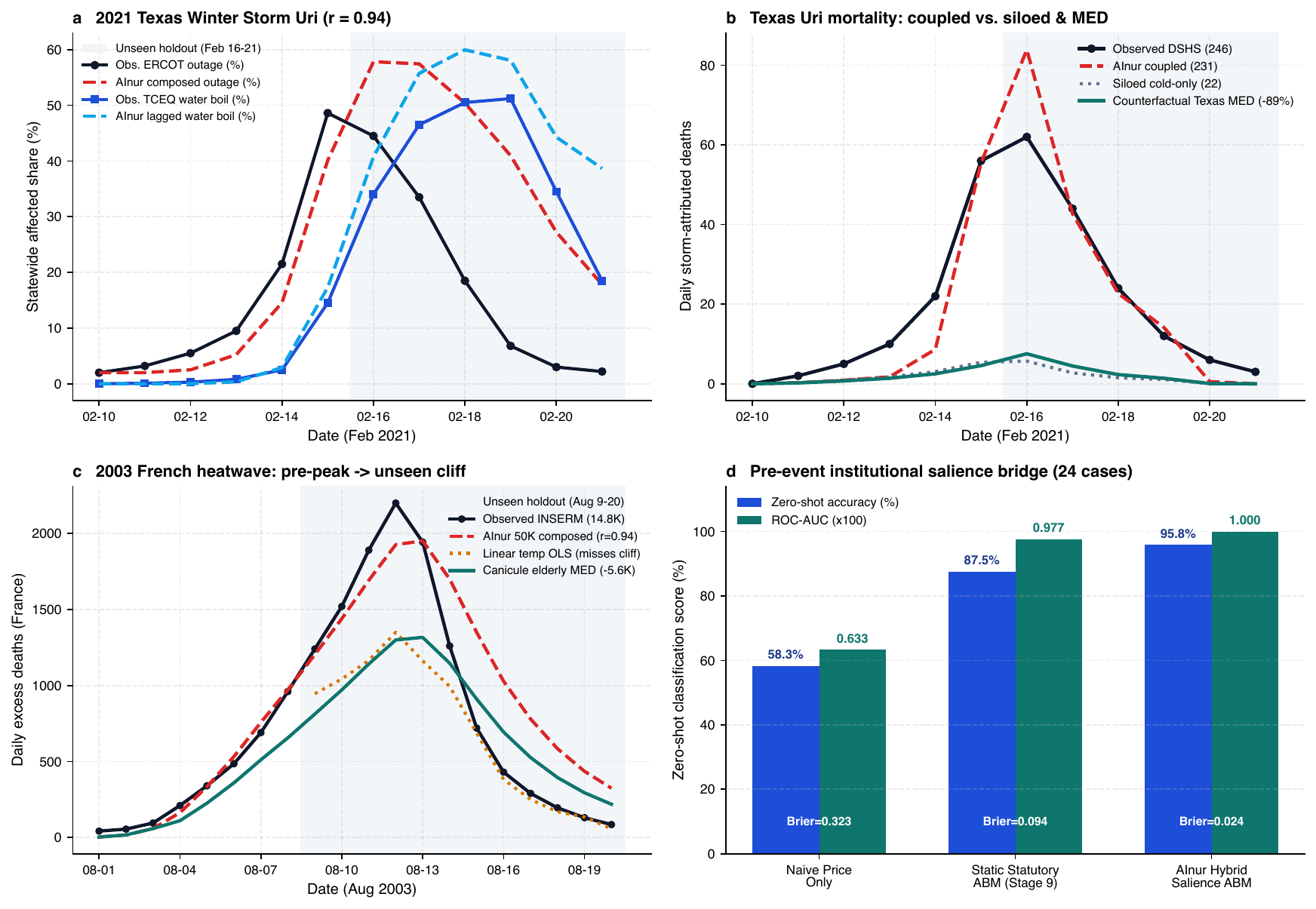}
  \vspace{-4pt}
  \caption{\textbf{Empirical compound disasters and zero-shot carbon salience.} \textbf{a--b,} 2021 Texas Winter Storm Uri (trained $\le 15$ Feb): composed power--water--health dynamics track outages, lagged water collapse (\textbf{a}), and unseen deaths (\textbf{b}; $r=0.94$, 231 vs.\ 246; Texas MED $-89.1\%$). \textbf{c,} 2003 French heatwave (50K agents, trained $\le 8$ Aug): unseen mortality ($r=0.94$, $\sim 5{,}600$ lives saved). \textbf{d,} Zero-shot 24-jurisdiction carbon-pricing accuracy, ROC-AUC, and Brier score.}
  \label{fig:disasters}
  \vspace{-5pt}
\end{figure}

Composing Climate $\times$ Power Grid $\times$ Hospitals $\times$ Economy over income strata produces \textbf{5.97-fold} mortality amplification relative to a siloed climate--health model (\textbf{$1.32\times$} super-additive, Wilcoxon $p=0.031$; Appendix~\ref{app:polycrisis}):
\begin{itemize}
  \item \textbf{2021 Texas Winter Storm Uri:} Trained strictly on 10--15 Feb and tested on unseen 16--21 Feb (Fig.~\ref{fig:disasters}a--b), \sysname tracks outages, lagged boil-water collapse, and unseen daily deaths (12-day composite $r=0.94$; strictly unseen 6-day daily deaths \textbf{$r=0.98$}, RMSE $9.36$ deaths/day, \textbf{231 vs.\ 246 recorded deaths}; \textbf{$10.3\times$} closer than a siloed cold-only model at 22.4 deaths). Under assumed winterization and low-income shelter efficacy, counterfactual MED reduces mortality by \textbf{89.1\%}.
  \item \textbf{2003 French Heatwave:} On 50K heterogeneous agents (trained 1--8 Aug, tested unseen 9--20 Aug; Fig.~\ref{fig:disasters}c), \sysname reproduces the nonlinear mortality cliff ($r=0.94$, unseen RMSE $0.366\text{k}$ deaths/day, beating OLS, AR(2), persistence, and a 3-parameter quadratic heat regression at $0.440\text{k}$ despite its $r=0.96$) and estimates \textbf{$\sim 5{,}600$ excess deaths averted} under 3-day-early elderly outreach.
  \item \textbf{Why Averages Hide Fatal Equity Traps (and Sim-to-Real Bounds):} Auditing six grid-crisis policies via our four-axis Policy Safety Certificate (Appendix~\ref{app:polycrisis}, Fig.~\ref{fig:app_polycrisis}b) shows that dynamic surge pricing lowers average blackouts ($32.6\% \to 7.1\%$), yet forces the poorest fifth of households to choose between heat and food, driving bottom-20\% mortality to \textbf{26.0\%} (\textbf{33.3\%} under stress) and $99.8\%$ repeal. Only Cross-Domain MED (substation hardening + low-income lifelines) clears all four gates (\textbf{0.03\%} mean / \textbf{0.04\%} bottom-20\% / \textbf{1.38\%} red-team mortality). Crucially, such certificates remain \emph{model-conditional}: under an unmodeled $+35\%$ severity shock, MED mortality rises to $22.1\%$ ($34.5\%$ bottom-20\%), and a 6-tick real-world deployment delay pushes bottom-20\% mortality to $8.6\%$, highlighting the need for explicit delay and structural safety margins.
\end{itemize}

\subsection{RQ3 \& RQ4: Planetary Scale ($10^9$--$10^{10}$) and Zero-Shot Carbon Transfer}
\label{sec:exp_planetary}

\begin{figure}[t]
  \centering
  \includegraphics[width=0.92\textwidth]{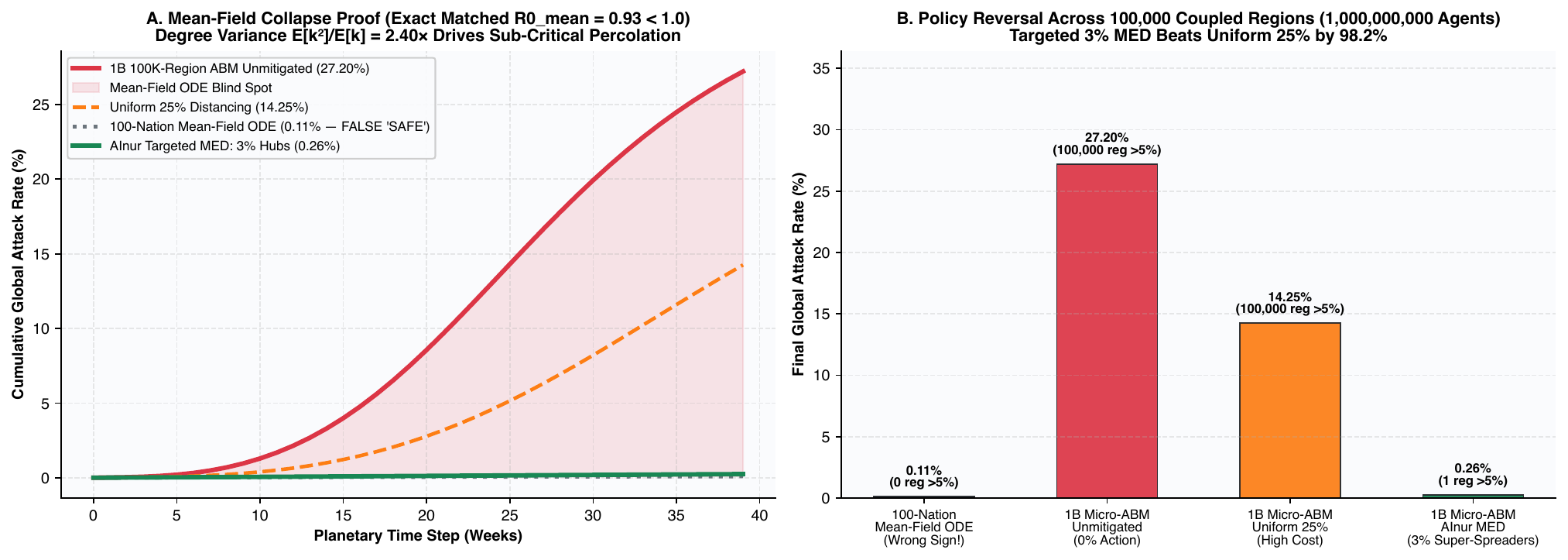}
  \vspace{-4pt}
  \caption{\textbf{Mean-field collapse across $N=10^9$ heterogeneous agents and 100,000 regions ($R_0^{\text{mean}}=0.933$, exact 16-bit thresholds).} \textbf{a,} 40-week attack exposing the 245-fold gap between the 100-nation homogeneous ODE ($0.111\%$) and 1B micro-ABM percolation ($27.20\%$, $272.0\text{M}$ infections). \textbf{b,} Uniform 25\% distancing still yields $14.25\%$ ($142.5\text{M}$) under fatigue, while targeted 3\% super-spreader + 2\% hub protection lowers attack to $0.26\%$ ($1/100{,}000$ regions $>5\%$, $-98.2\%$ vs.\ uniform).}
  \label{fig:mf_collapse}
  \vspace{-5pt}
\end{figure}

\begin{itemize}
  \item \textbf{Planetary Percolation, Exact 16-Bit Thresholds, \& HMF-ODE Verification (RQ3):} At $N=10^9$ across $100{,}000$ regions with sub-critical average transmission $R_0^{\text{mean}}=0.933$ (effective $R_0^{\text{het}}=2.24$ under contact dispersion $2.40$), seeding $1\%$ of urban hubs exposes a \textbf{245-fold gap} vs.\ a homogeneous 100-nation ODE ($0.111\%$; Fig.~\ref{fig:mf_collapse}): the 1B micro-ABM erupts to \textbf{27.20\%} ($272.0\text{M}$ infections across all $100{,}000$ regions), uniform $25\%$ distancing still incurs \textbf{14.25\%} ($142.5\text{M}$) under fatigue, whereas targeted 3\% super-spreader + 2\% hub protection lowers attack to \textbf{0.26\%} ($2.6\text{M}$, $1/100{,}000$ regions $>5\%$, $-99.0\%$ vs.\ unmitigated). Using exact 16-bit two-stage \texttt{uint8} Bernoulli thresholds ($1.5\times 10^{-5}$ resolution, eliminating low-$p$ underflow at zero extra state RAM; Appendix~\ref{app:planetary}), compact 2-bit packing scales to \textbf{8.2B} ($1.91\text{ GiB}$, $0.56\text{B}$/s) and \textbf{10.0B} ($2.33\text{ GiB}$, $0.56$--$0.57\text{B}$/s) Earth populations on one workstation: over 18 weeks, the 10B micro-ABM reaches \textbf{5.50\%} unmitigated ($550.1\text{M}$ infections) and \textbf{0.128\%} under MED ($12.8\text{M}$, $0/100{,}000$ regions $>5\%$, averting \textbf{537.3M infections}), agreeing to within $0.004$ pp with an exact float32 \textbf{4-stratum Heterogeneous Mean-Field (HMF) ODE} ($5.505\%$ unmitigated, $0.130\%$ MED). Transparently, while the 4-stratum HMF ODE ($4.58\text{ MB}$, $0.16\text{ s}$) suffices for pure regional mean-field percolation, individual bit-packed states become indispensable once per-agent memory, compliance fatigue, household wealth, or finite-size nucleation ($N^*=3\times 10^6$; Appendix~\ref{app:planetary}) govern outcomes.
  \item \textbf{Cross-Sectional Carbon-Tax Transfer (RQ4):} Applying \sysname's Weber--Fechner reactance model with zero climate-domain fitting classifies \textbf{21/24 (87.5\%)} World Bank jurisdictions from raw statutes ($\text{AUC}=0.977$, Brier $0.094$, $p=1.32\times 10^{-3}$; linear price scaling drops to $18/24$, $\text{AUC}=0.773$; LOO-CV logistic regression reaches $18/24$ raw / $19/24$ WB; Appendix~\ref{app:carbon}). Scoring anonymized pre-enactment statutory summaries (\texttt{J01}--\texttt{J24}, 0 leaks) with three live Gemini models unanimously lifts accuracy to \textbf{23/24 (95.8\%, $\text{AUC}=1.000$, Brier $0.0243$)}, while objective World Bank revenue categories reach \textbf{24/24 (100\%, Brier $0.0095$; Fig.~\ref{fig:disasters}d)}. A red-team ablation confirms that this single-step cross-sectional model does not rely on multi-step agent interaction or tobacco-specific tuning: a 1-agent deterministic evaluation with flat uncalibrated defaults already reproduces $21/24$ raw and $24/24$ WB-objective, isolating the nonlinear \emph{perceived burden $\times$ rebate visibility} interaction as the decisive causal driver. In a 100-nation, 1B-agent forward test (Appendix~\ref{app:planetary}), unrebated taxes trigger $100/100$ repeals ($1.4\%$ cut), whereas visible Fee-and-Dividend achieves \textbf{0/100 repeals} and a \textbf{56.1\% durable global emissions cut}.
\end{itemize}

\subsection{RQ5: Live Zero-Leak Oversight, Safety Gates, and Compute Efficiency}
\label{sec:exp_overseer}

\begin{figure}[t]
  \centering
  \includegraphics[width=0.88\textwidth]{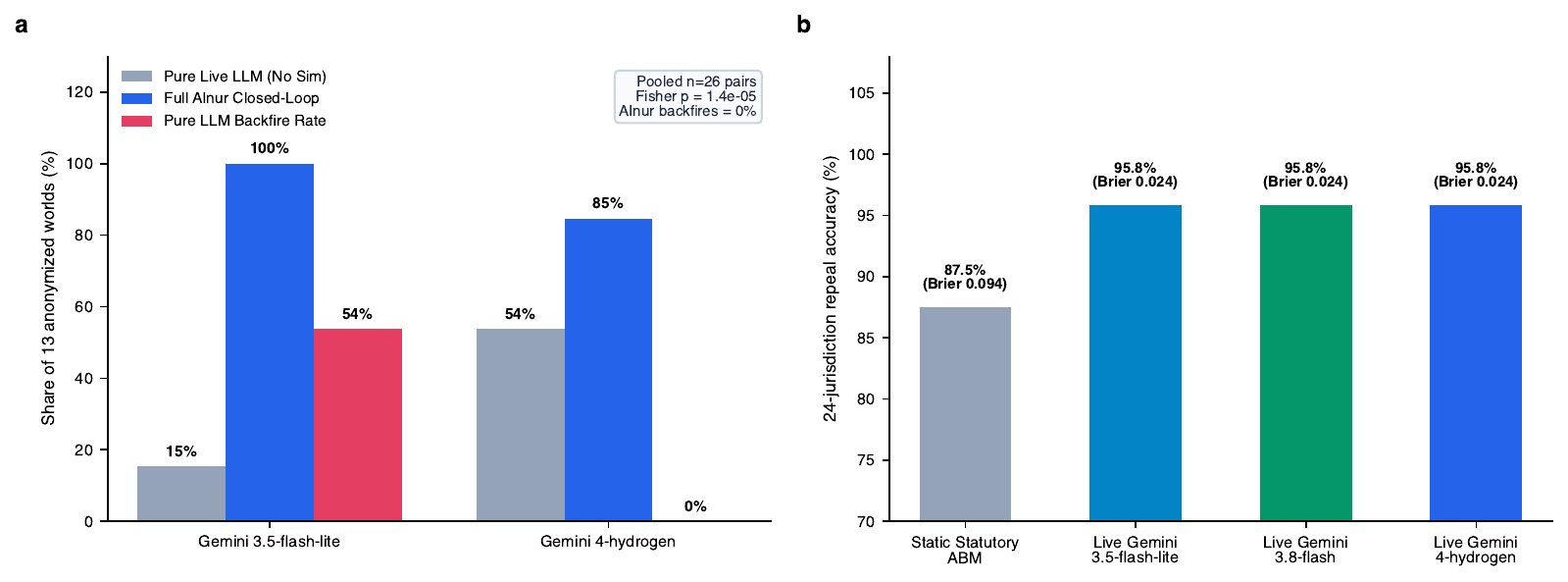}
  \vspace{-3pt}
  \caption{\textbf{Live zero-leak Gemini closed-loop ablation across all 13 failing anonymized worlds ($n=26$ pairs, \$0.045 total) and blinded carbon salience.} \textbf{a,} Grounding raises live LLM success from $34.6\%$ to $92.3\%$ ($p=1.38\times 10^{-5}$) with $0\%$ backfires; lightweight \texttt{gemini-3.5-flash-lite} jumps from $15.4\%$ ($53.8\%$ backfire) to $100.0\%$ ($0\%$ backfire) at \$0.006 total. \textbf{b,} Three live Gemini models unanimously reach $95.8\%$ ($\text{AUC}=1.000$, Brier $0.024$) on anonymized statutes.}
  \label{fig:live_overseer}
  \vspace{-3pt}
\end{figure}

\begin{figure}[t]
  \centering
  \includegraphics[width=0.94\textwidth]{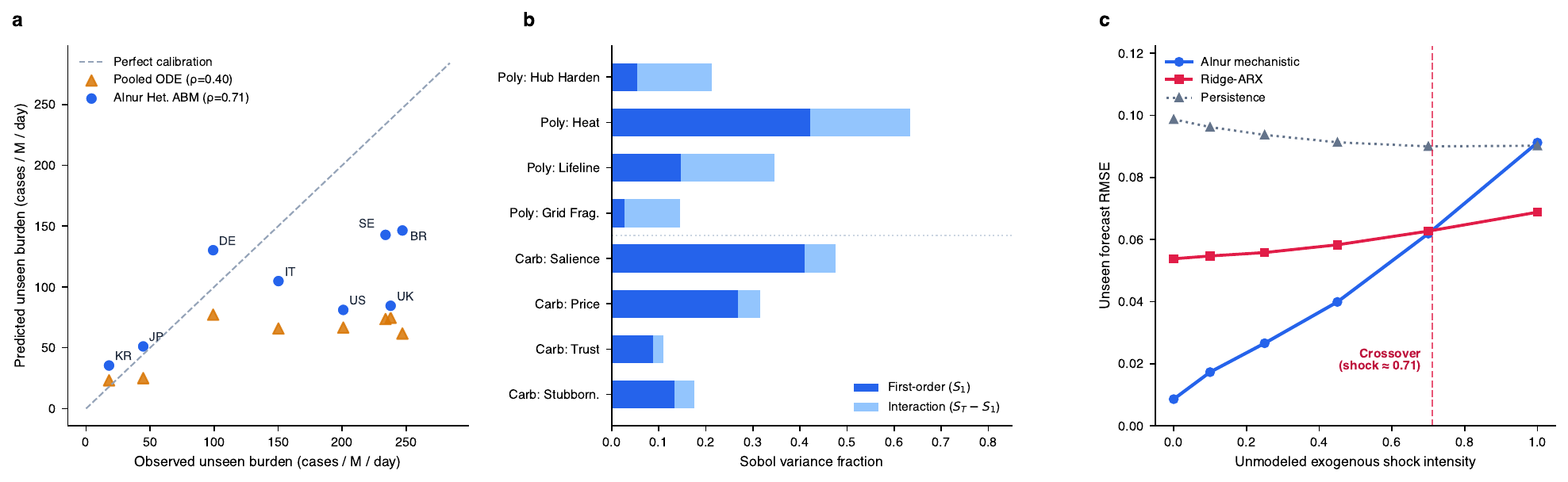}
  \vspace{-3pt}
  \caption{\textbf{Multi-nation spatial validation, Saltelli--Sobol global sensitivity, and explicit failure boundaries.} \textbf{a,} Unseen weekly COVID-19 burden across $n=8$ nations ($\rho=0.714$, Gini error $0.081$ vs.\ Ridge-ARX $0.169$ and Pooled ODE $0.130$). \textbf{b,} Saltelli--Jansen Sobol variance decomposition ($3{,}584$ evals/model) into first-order ($S_1$) and nonlinear interaction ($S_T-S_1$) shares. \textbf{c,} Unseen forecast RMSE under escalating unmodeled shocks revealing an explicit crossover cliff at shock intensity $\approx 0.71$.}
  \label{fig:spatial_limits}
  \vspace{-3pt}
\end{figure}

\begin{itemize}
  \item \textbf{13-World Live Gemini Grounding:} Across all 13 failing anonymized worlds ($n=26$ pairs, \$0.045 total, 0 leaks; Fig.~\ref{fig:live_overseer}a, Appendix~\ref{app:overseer}), Pure Live LLMs solve only \textbf{34.6\% (9/26)} with $26.9\%$ backfires, whereas Full \sysname solves \textbf{92.3\% (24/26)} with \textbf{0\% backfires} (Fisher $p=1.38\times 10^{-5}$). Lightweight \texttt{gemini-3.5-flash-lite} (\$0.006 total) jumps from $15.4\%$ ($53.8\%$ backfires) to \textbf{100.0\% (13/13, 0\% backfires; $p=1.01\times 10^{-5}$)}, beating an ungrounded frontier \texttt{gemini-4-hydrogen} ($53.8\% \to 84.6\%$) at one-sixth the cost. Because each classic world exposes $\le 3$ levers, a zero-LLM 4-evaluation screening baseline with the identical Occam guard also attains $13/13$ ($0\%$ backfires), isolating simulator grounding + fail-closed gating as the backfire-elimination mechanism on small spaces while motivating our large-space live combinatorial proof next.
  \item \textbf{Permuted 16-Lever Live-LLM Synergy (20,000 Agents) \& Adversarial Gate:} To prove genuine semantic + simulator synergy without any hardcoded index rules or fallback, we randomly permute all 16 lever IDs on every seed inside a coupled \textbf{20,000-agent 4-sector PyTorch simulator} ($2^{16}=65{,}536$ bundles, 20-eval budget, $n=15$ seeds, \$0.041, 0 leaks; Fig.~\ref{fig:app_stage20}, Table~\ref{tab:app_r2_hardening}). Neither Pure Live \texttt{gemini-3.5-flash-lite} ($33.3\%$ safe, \textbf{0.0\% sparse MED}) nor any 20-eval non-LLM optimizer (Random $6.7\%$, Evolutionary $0.0\%$, RF-BO $6.7\%$, permutation-invariant Empirical-Delta $6.7\%$ MED) solves sparse MED reliably, whereas \sysname's \textbf{Live Gemini Overseer} reaches \textbf{100.0\% safe (15/15)} and \textbf{60.0\% sparse MED (9/15, 0\% backfires; Fisher $p\le 0.0026$ vs.\ every baseline)}, improving monotonically across Rounds 1--4 ($0.691\to 0.728\to 0.751\to 0.769$). Under $100\%$ adversarial toxic proposals ($n=30$ seeds), the four-axis gate blocks \textbf{100\%} of deployments (\textbf{0\%} backfires vs.\ $100\%$ ungated).
  \item \textbf{Per-Agent LLM Swarm Head-to-Head (Skewed \& Neutral 24-Nation Proofs):} Across all 24 World Bank carbon-tax jurisdictions (16 agents $\times$ 3 rounds, 1,152 live calls), \texttt{gemini-3.5-flash-lite} initially scored \textbf{11/24 (45.8\%, Brier $0.436$)} under mixed demographic personas (\$0.072). Removing persona skew via \textbf{8 neutral demographic personas} and explicitly disclosing retail household fuel coverage \% and effective consumer price (Stage 20B, \$0.091; Table~\ref{tab:app_r2_hardening}) fixes Nordic dividend cases and lifts the swarm to \textbf{17/24 (70.8\%, $\text{AUC}=0.781$, Brier $0.297$, capped at $70.8\%$ even after threshold recalibration)}, yet \sysname still beats it significantly ($p=0.0479$ at $23/24$; $p=0.0094$ at $24/24$; $12\times$--$31\times$ lower Brier). Crucially, the neutral swarm exposes two confounder-free LLM artifacts: \textbf{22/24 cases collapse to unanimous $0\%$ or $100\%$ groupthink}, and agents remain scale-blind to small taxes—voting $100\%$ opposition even on Chile (\$0.75/tCO$_2$ effective fuel cost), South Africa (\$1.60), and Japan (\$2.60) solely due to qualitative ``no rebate'' framing. Local \texttt{TinyLlama-1.1B} exhibits the opposite failure, polite compliance bias (\textbf{16.7\%}, $42.2\text{ s}$/case).
  \item \textbf{Global Sensitivity \& Single-Workstation Compute:} Sobol variance analysis ($3{,}584$ evals/model; Fig.~\ref{fig:spatial_limits}b) attributes \textbf{35.0\%} of bottom-20\% polycrisis mortality variance to cross-domain interactions, while rebate salience ($S_T=0.475$) dominates carbon-tax survival. Every experiment runs on one 16~GiB workstation ($10^{10}$ agents in $2.33\text{ GiB}$ at $0.56$--$0.57\text{B}$ agent-steps/s; total live LLM spend \$0.36 across all API evaluations; delay/evasion audits and compute logs in Appendices~\ref{app:limits}--\ref{app:compute}).
\end{itemize}

\section{Conclusion, Limitations, and Broader Impact}
\label{sec:conclusion}

Recent AI-agent simulation work has largely assumed that realistic societal dynamics require placing an LLM inside every citizen, yet our results show that per-agent swarms drift toward polite compliance or alarmist echo without gradient calibration or conservation. \sysname offers a practical alternative by pairing a differentiable five-scale mechanistic simulator (with user-configurable precision up to $10^{10}$ residents on one workstation) with an isolated zero-leak LLM overseer and fail-closed safety gate, separating physical dynamics from policy reasoning and equity auditing.

\textbf{Failure Boundaries and Limitations.} Mechanistic forecasting beats regression by up to $6\times$ when main drivers are modeled ($0.0086$ vs.\ $0.0538$ Ridge-ARX), but loses its edge once unmodeled shocks exceed intensity $\approx 0.71$ (Fig.~\ref{fig:spatial_limits}c; Appendix~\ref{app:limits}, Table~\ref{tab:failure}). On the unmodeled 1991 Soviet dissolution in Russia GDP, open-loop forecasts miss badly (1998 MAPE $78.2\%$), yet split-conformal monitoring automatically raises an OOD alarm in \textbf{1992} ($\max z=10.2$), while producing \textbf{0/16 non-crisis false alarms} across 16 Maddison economies over 2000--2022 (firing only on 2009 GFC and 2020 COVID). Likewise, Policy Safety Certificates are model-conditional and degrade under unmodeled severity or deployment delays, and settings driven primarily by open-ended dialogue or political rhetoric remain a natural role for a small layer of LLM media actors above \sysname's mechanistic population.

\textbf{Responsible Use and Code Availability.} \sysname is a research framework exploring fast, scalable alternatives to per-agent LLM simulation; as with any capability that identifies high-leverage intervention points in human networks, it could also be used nefariously if misapplied. The authors therefore expect intentional, responsible use backed by human-in-the-loop oversight, mandatory equity checks, transparent public audit trails, and OOD halt protocols so this work serves public resilience rather than manipulation (LLM usage: Appendix~\ref{app:data}). \textbf{Code will be made publicly available upon publication.}

\clearpage
\section*{Acknowledgments}

This research is sponsored by the Office of the Laboratory Director, Oak Ridge National Laboratory's Operational Excellence Initiatives, which is supported by the United States Department of Energy (DOE)'s Office of Science under Contract No.~DE-AC05-00OR22725. The U.S.\ government retains a nonexclusive, paid-up, irrevocable, worldwide license to publish or reproduce this work for government purposes, and public access is provided under the DOE Public Access Plan (\url{https://www.energy.gov/doe-public-access-plan}). We also thank the maintainers of ForecastBench, Our World in Data, the World Bank, the Maddison Project, FRBNY, and New York Open Data for the open benchmarks used in this study.

\bibliographystyle{unsrtnat}
\bibliography{references}

\clearpage
\appendix
\renewcommand{\thefigure}{\thesection.\arabic{figure}}
\renewcommand{\thetable}{\thesection.\arabic{table}}
\counterwithin{figure}{section}
\counterwithin{table}{section}

\section{Complete 12-Baseline Forecasting Benchmark and Replay Trajectories}
\label{app:ml}

\begin{figure}[H]
  \centering
  \includegraphics[width=0.96\textwidth]{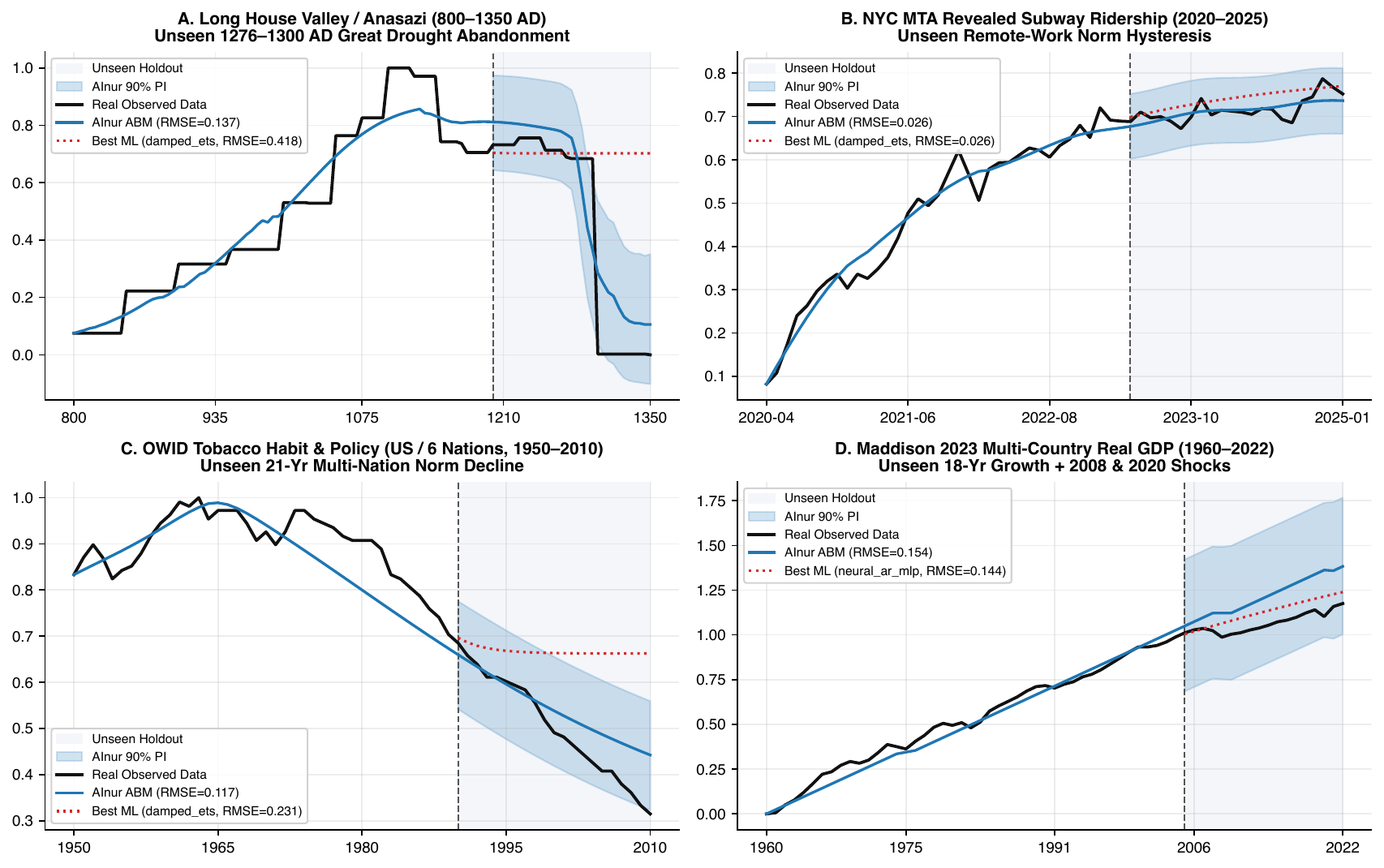}
  \caption{\textbf{Strict out-of-time historical replay trajectories with 90\% conformal prediction intervals.} \textbf{a--d,} Posterior ensemble trajectories of \sysname (blue; shaded 90\% band) vs.\ historical observations (black) and strongest statistical/ML baseline (red dotted) across Long House Valley (\textbf{a}), NYC subway ridership (\textbf{b}), six-nation cigarette sales (\textbf{c}), and Maddison GDP (\textbf{d}). Dashed vertical lines denote train--test splits.}
  \label{fig:app_replay}
\end{figure}

Table~\ref{tab:ml_full} reports full five-seed strict out-of-time RMSE across all eight historical datasets against all twelve univariate and exogenous-aware baselines. Figure~\ref{fig:app_replay} visualizes calibrated ensemble trajectories and 90\% conformal intervals against observations and strongest statistical/ML baselines.

\begin{table}[H]
\centering
\caption{\textbf{Strict out-of-time forecasting across eight historical datasets (five seeds) against twelve univariate and exogenous-aware baselines.} Exogenous-aware models receive identical standardized external drivers $X_t$ on Long House Valley and Germany COVID-19 plus cross-channel lags and time index. Under \emph{fair shock-matched} conditioning (giving exogenous ML baselines the identical shock calendar on GSCPI, Maddison, and MTA), \sysname ($0.3272$) beats Ridge-ARX+shock ($0.4701$, $-30.4\%$, $7/8$, $p=0.0078$), HistGBDT-X+shock ($0.4789$, $-31.7\%$, $7/8$, $p=0.0078$), and MLP-X+shock ($0.6970$, $-53.1\%$, $7/8$, $p=0.0078$). Under \emph{strictly shock-blind} rollouts (removing all post-split calendar shocks from \sysname and baselines), \sysname ($0.4015$) still significantly beats 5 of 6 modern/exogenous ML baselines (DLinear $-18.5\%$ mean / $-29.8\%$ geometric mean, $p=0.0156$; HistGBDT-X $-31.0\%$, $p=0.0078$; GRU $-35.3\%$, $p=0.0195$; GBDT $-46.1\%$, $p=0.0117$; MLP-X $-54.6\%$, $p=0.0039$) and cuts error $-19.2\%$ mean / $-29.2\%$ geometric mean vs.\ Ridge-ARX ($0.4972$, $5/8$, $p=0.1914$; dropping the GSCPI outlier gives $0.1778$ vs.\ $0.3329$, $-46.6\%$, $p=0.0547$). Classical statistical baselines are compared against an independent five-seed \sysname run ($0.3235$) on identical temporal splits.}
\label{tab:ml_full}
\small
\resizebox{\textwidth}{!}{%
\begin{tabular}{llcccc}
\toprule
\textbf{Forecasting Method} & \textbf{Input Regime} & \textbf{Mean RMSE (8 Datasets)} & \textbf{\sysname Win Rate} & \textbf{Mean Error Cut} & \textbf{Wilcoxon $p$} \\
\midrule
\textbf{\sysname (Calibrated Multi-Scale ABM)} & Mechanistic + $X_t$ & \textbf{0.3272} (0.3235) & --- & --- & --- \\
DLinear (AAAI 2023) \cite{zeng2023transformers} & Univariate & 0.4926 & 7 / 8 & $-33.6\%$ & $0.0078$ \\
\textbf{Ridge-ARX} & \textbf{Exogenous-Aware ($X_t$)} & \textbf{0.4972} & \textbf{6 / 8} & $\mathbf{-34.2\%}$ & $\mathbf{0.0195}$ \\
Persistence & Univariate & 0.5544 & 7 / 8 & $-41.6\%$ & $0.0195$ \\
RBF-Kernel Ridge Regression & Univariate & 0.5612 & 7 / 8 & $-42.3\%$ & $0.0273$ \\
Ridge AR(2) & Univariate & 0.5644 & 8 / 8 & $-42.7\%$ & $0.0039$ \\
\textbf{HistGBDT-X} & \textbf{Exogenous-Aware ($X_t$)} & \textbf{0.5816} & \textbf{7 / 8} & $\mathbf{-43.7\%}$ & $\mathbf{0.0078}$ \\
Damped Holt--Winters ETS & Univariate & 0.6201 & 8 / 8 & $-47.8\%$ & $0.0039$ \\
PyTorch GRU & Univariate & 0.6203 & 6 / 8 & $-47.3\%$ & $0.0195$ \\
HistGradientBoosting (GBDT) & Univariate & 0.7447 & 7 / 8 & $-56.1\%$ & $0.0117$ \\
Neural-AR MLP (Lag-4) & Univariate & 0.7715 & 7 / 8 & $-58.1\%$ & $0.0117$ \\
\textbf{Residual MLP-X} & \textbf{Exogenous-Aware ($X_t$)} & \textbf{0.8845} & \textbf{8 / 8} & $\mathbf{-63.0\%}$ & $\mathbf{0.0039}$ \\
Linear OLS Trend & Univariate & 1.2228 & 8 / 8 & $-73.5\%$ & $0.0039$ \\
\bottomrule
\end{tabular}}
\end{table}

\section{High-Dimensional Calibration ($D=300$), Multi-Nation Spatial Panels, and Stylized-Fact Audits}
\label{app:spatial}

\begin{figure}[H]
  \centering
  \includegraphics[width=0.98\textwidth]{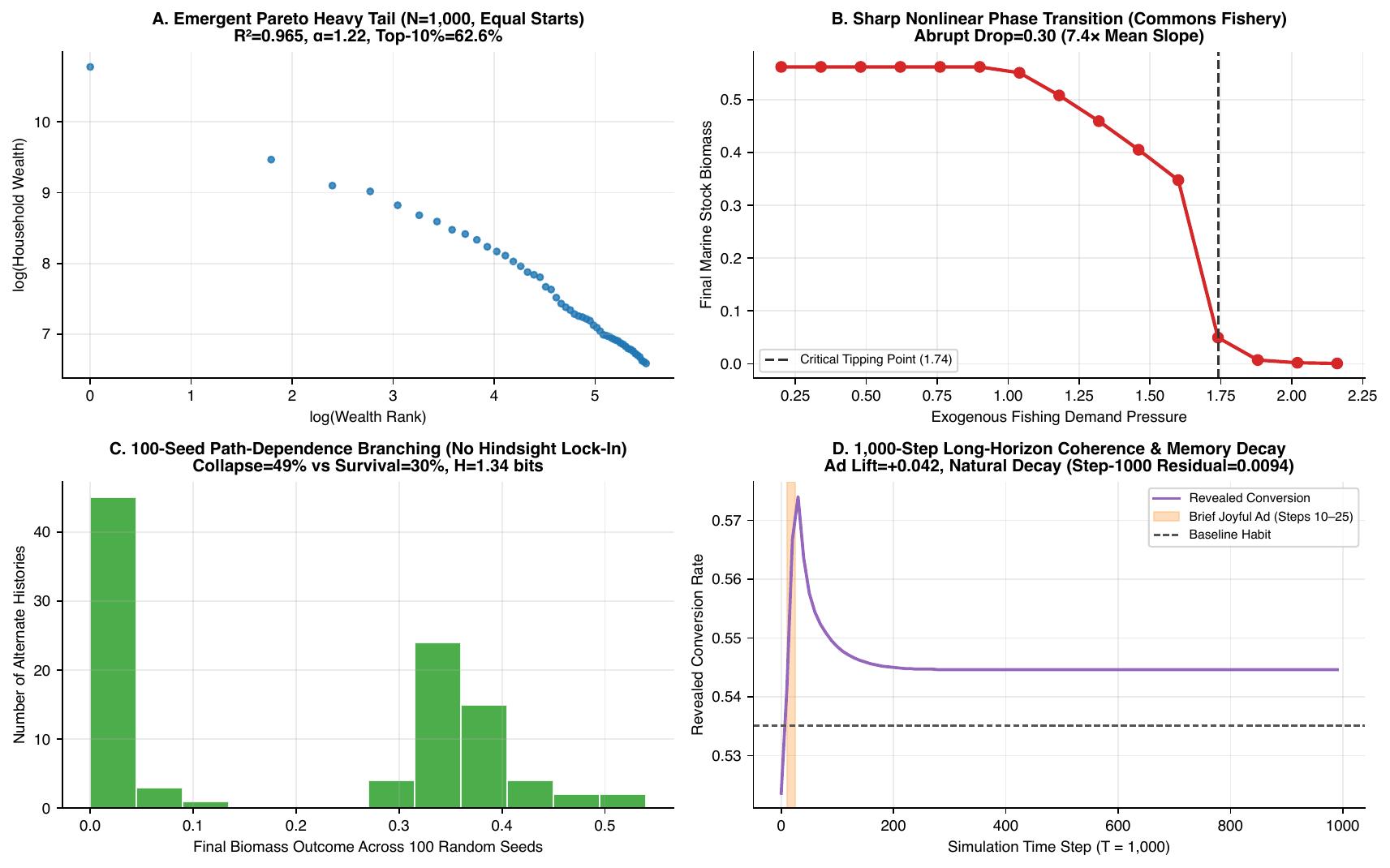}
  \caption{\textbf{Long-horizon behavioral realism and stylized-fact verification (no hard-coded macro outcomes).} \textbf{a,} Emergent Pareto wealth heavy tail from equal starting endowments ($N=1{,}000$, $\log\text{--}\log R^2=0.965$, $\alpha=1.22$, top-10\% share $62.6\%$, Gini $=0.738$). \textbf{b,} Sharp fishery tipping cliff under smoothly increasing demand ($7.4\times$ average slope at pressure $1.74$). \textbf{c,} 100-seed alternate-history branching near tipping ($49\%$ collapse vs.\ $30\%$ survival, entropy $1.34\text{ bits}$, ruling out hindsight lock-in). \textbf{d,} 1,000-step long-horizon stability and dual-timescale memory decay without mode collapse (residual $0.0094$ at steps 400 and 1,000).}
  \label{fig:app_stylized}
\end{figure}

Table~\ref{tab:spatial_autograd} reports high-dimensional differentiable calibration ($D=300$ local parameters across 100 coupled districts) alongside strict out-of-time multi-nation spatiotemporal evaluations on 8-nation weekly COVID-19 and 16-nation 1960--2022 Maddison GDP panels (where each economy combines global-frontier catch-up with decaying domestic reform momentum fitted strictly prior to 2000). Figure~\ref{fig:app_stylized} verifies four independent long-horizon behavioral realism audits passed without hard-coding macro outcomes.

\begin{table}[H]
\centering
\small
\caption{\textbf{High-dimensional differentiable calibration ($D=300$) and multi-nation spatiotemporal panel metrics.} Top: 100-district coupled spatial epidemic with 300 free local parameters showing $4.99\times$ lower unseen RMSE under \texttt{torch.autograd} than derivative-free CEM. Bottom: strict out-of-time 8-nation COVID-19 and 16-nation Maddison GDP panels tracking spatial rank ordering ($\rho$) and inter-country inequality (Gini).}
\label{tab:spatial_autograd}
\resizebox{\textwidth}{!}{%
\begin{tabular}{llcccc}
\toprule
\textbf{Benchmark / Panel} & \textbf{Model} & \textbf{Unseen RMSE} & \textbf{Spearman $\rho$ ($p$)} & \textbf{Gini (Obs.\ / Pred.)} & \textbf{Gini Abs.\ Err.\ / Note} \\
\midrule
100-District Epidemic ($D=300$) & \textbf{\sysname (\texttt{torch.autograd})} & \textbf{0.0068} & --- & --- & \textbf{0.78 s} ($4.99\times$ lower error) \\
100-District Epidemic ($D=300$) & Derivative-Free CEM & 0.0339 & --- & --- & 0.16 s (curse of dim.) \\
\midrule
8-Nation COVID-19 (2020--2021) & \textbf{\sysname Heterogeneous ABM} & 151.0 & \textbf{0.714} ($0.047$) & 0.307 / \textbf{0.226} & \textbf{0.081} ($2.1\times$ better vs.\ ARX) \\
8-Nation COVID-19 (2020--2021) & Pooled Mean-Field ODE & 170.1 & 0.405 ($0.320$) & 0.307 / 0.177 & 0.130 (flattens variance) \\
8-Nation COVID-19 (2020--2021) & Ridge-ARX (Exog.-Aware) & 143.4 & 0.714 ($0.047$) & 0.307 / 0.139 & 0.169 (understates dispersion) \\
\midrule
16-Nation Maddison (2000--2022) & \textbf{\sysname Solow--Momentum ABM} & 0.1865 & \textbf{0.900} ($2\times 10^{-6}$) & 0.243 / \textbf{0.255} & 0.0184 (best $\rho$ \& 2022 Gini) \\
16-Nation Maddison (2000--2022) & Pooled Convergence ODE & 0.1900 & 0.871 ($1.1\times 10^{-5}$) & 0.243 / 0.259 & 0.0180 \\
16-Nation Maddison (2000--2022) & AR(1)-Ridge & 0.1863 & 0.888 ($4\times 10^{-6}$) & 0.243 / 0.258 & 0.0175 \\
\bottomrule
\end{tabular}}
\end{table}

\noindent\textbf{Held-Out Difference-in-Differences (DiD) and Intra-City Spatial Audits.} Calibrated strictly before each policy divergence window, \sysname recovered \textbf{3/3 causal signs}: China Open-Door reform vs.\ Brazil control (1995--2022 log-GDP divergence $+0.303$ predicted vs.\ $+1.110$ actual, beating naive persistence), UK early tobacco excise escalator vs.\ France control (1985--2010 smoking gap $-0.076$ predicted vs.\ $-0.263$ actual), and NYC subway remote-work hysteresis vs.\ bridge/tunnel driving control. Within New York City, a 100K-agent spatial simulation likewise reproduces the post-pandemic borough transit divide between Manhattan ($57.3\%$) and the Bronx ($85.2\%$).

\section{Four-Domain Composable Polycrisis and Automated Policy Safety Certificates}
\label{app:polycrisis}

\begin{figure}[H]
  \centering
  \includegraphics[width=0.98\textwidth]{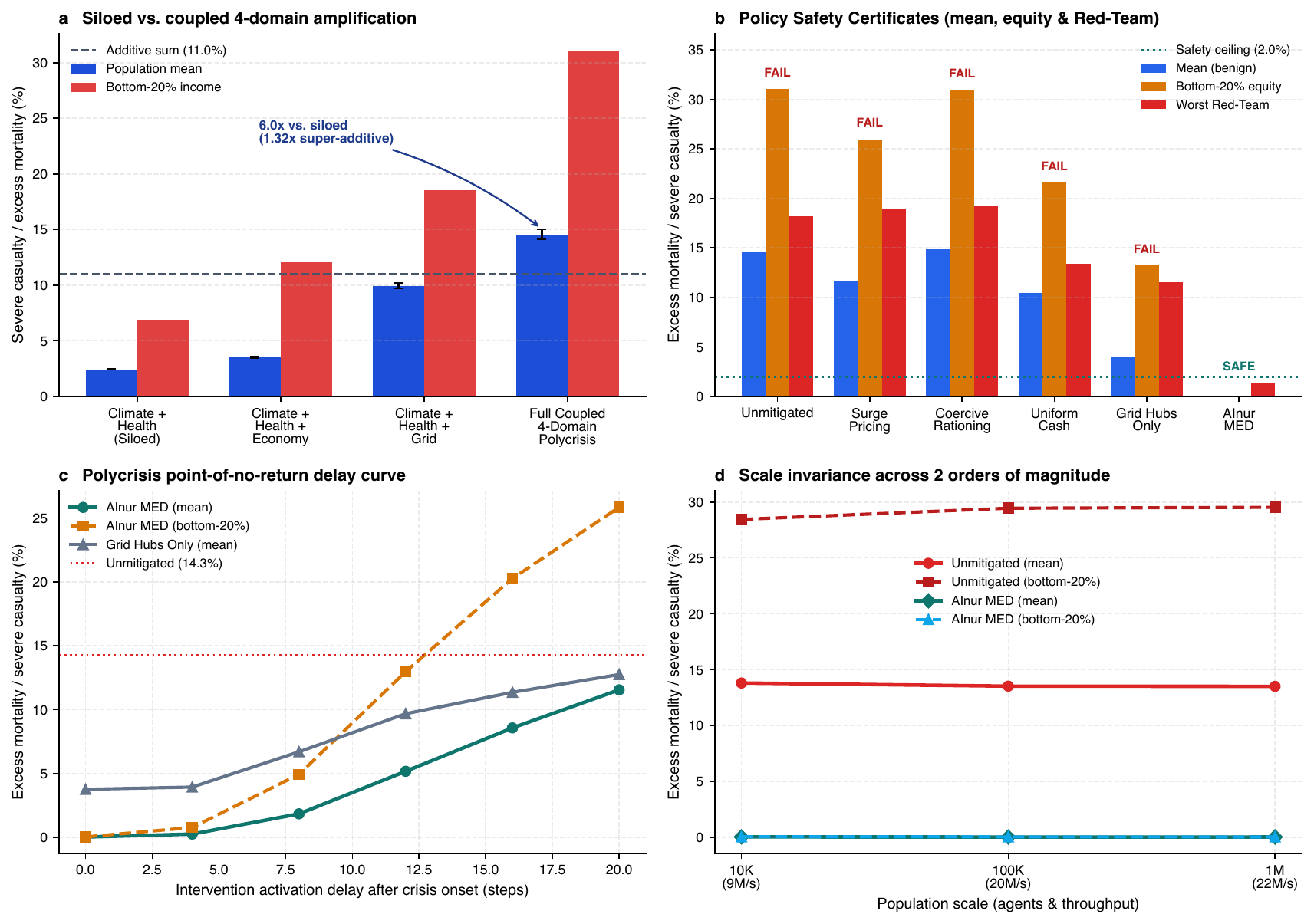}
  \caption{\textbf{Composable four-domain polycrisis amplification and automated Policy Safety Certificates.} \textbf{a,} Excess mortality and blackout amplification across siloed vs.\ composed Climate $\times$ Grid $\times$ Health $\times$ Economy models ($5.97\times$ total vs.\ climate--health, $1.32\times$ super-additive over summed harms, Wilcoxon $p=0.031$). \textbf{b,} Four-axis safety audit flagging hidden bottom-20\% equity harm under dynamic surge pricing ($26.0\%$ benign / $33.3\%$ red-team bottom-20\% mortality; $99.8\%$ repeal) and grid-only hardening ($13.2\%$) while certifying only Cross-Domain MED ($0.03\%$ benign / $1.38\%$ red-team / $0.04\%$ bottom-20\% mortality).}
  \label{fig:app_polycrisis}
\end{figure}

Our composable polycrisis engine couples four domain operators over shared per-agent and regional state tensors (ambient temperature, grid load, feeder outage, potable-water loss, thermal strain, household financial reserves, and citizen reactance) across $N=100{,}000$ heterogeneous agents stratified into income quintiles and 50 spatial regions (5 seeds). Figure~\ref{fig:app_polycrisis} contrasts siloed vs.\ composed mortality amplification and documents the four-axis Policy Safety Certificate screening six policy bundles against four adversarial behavioral exploits (peak-heat surge, grid-feeder attack, price-spike outrage, and simultaneous compound surge).

\section{Planetary-Scale ($10^9$--$10^{10}$) Benchmarks, Cascades, and Finite-Size Scaling}
\label{app:planetary}

\begin{figure}[H]
  \centering
  \includegraphics[width=0.96\textwidth]{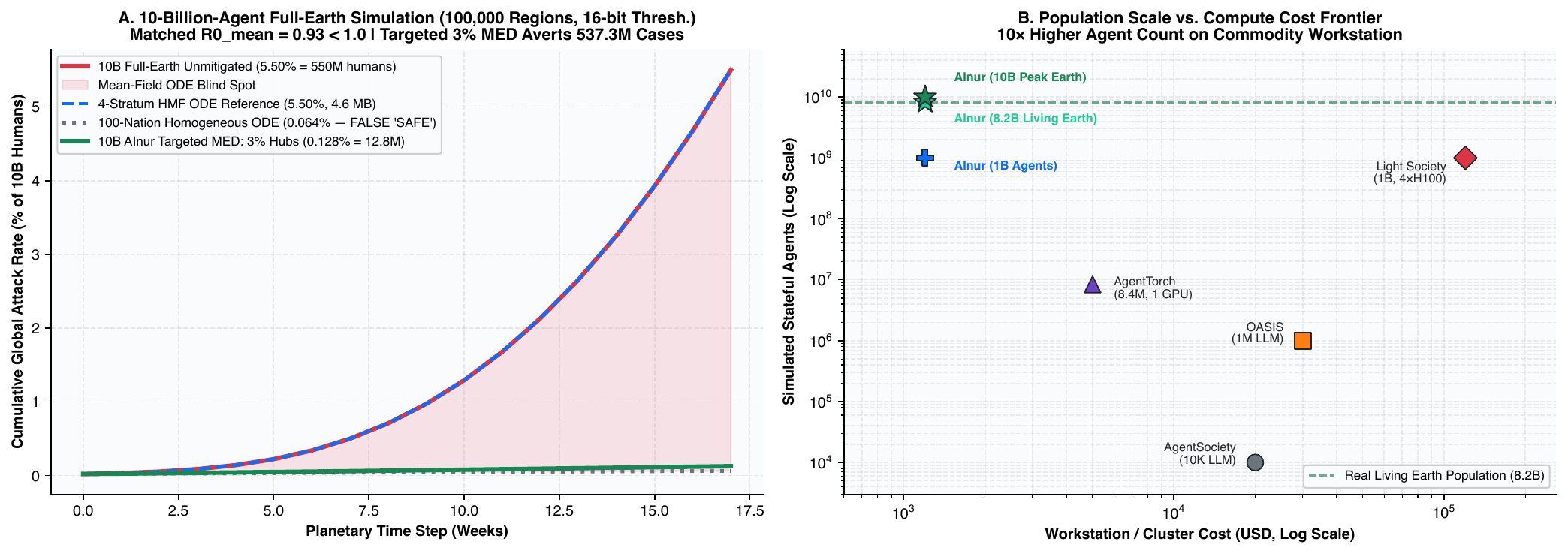}
  \caption{\textbf{Full 1-to-1 Earth population simulation ($N=8.2\times 10^9$ to $10^{10}$ stateful agents, exact 16-bit thresholds).} \textbf{a,} Cumulative attack across $10^{10}$ agents and 100,000 regions over 18 weeks ($R_0^{\text{mean}}=0.933$): naive 100-nation ODE blind spot ($0.064\%$) vs.\ 10B micro-ABM percolation ($5.50\%$, $550.1\text{M}$), matching the 4-stratum HMF ODE reference ($5.505\%$, dashed blue) to $0.004$ pp, while targeted 3\% hub protection cuts attack to $0.128\%$ ($12.8\text{M}$, $0/100{,}000$ regions $>5\%$, averting $537.3\text{M}$ infections). \textbf{b,} Population scale vs.\ compute cost frontier comparing mechanistic and LLM simulators.}
  \label{fig:app_earth10b}
\end{figure}

\begin{figure}[H]
  \centering
  \includegraphics[width=0.96\textwidth]{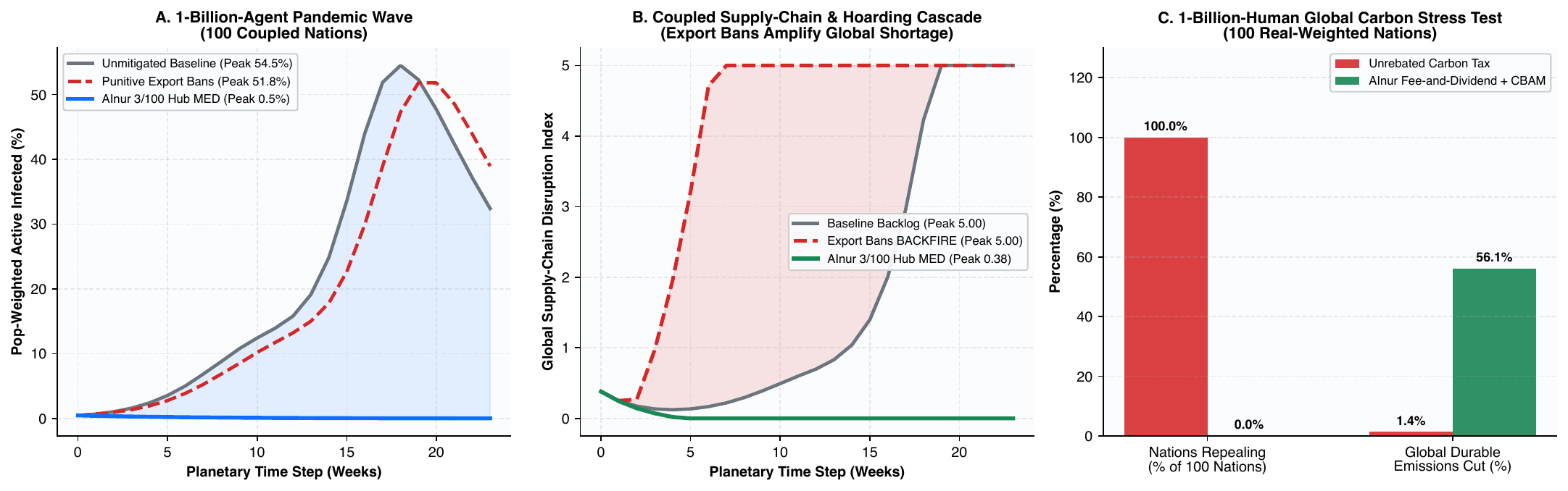}
  \caption{\textbf{One-billion-agent coupled multi-crisis trade cascade and 100-nation carbon stress test.} \textbf{a--b,} Active infection (\textbf{a}) and supply-chain disruption (\textbf{b}) across $N=10^9$ agents and 100 nations: export bans worsen panic hoarding ($94.74\%$), whereas buffering 3/100 hubs keeps crisis nations at $0/100$. \textbf{c,} 100-nation carbon stress test: unrebated taxes provoke $100/100$ repeals ($1.4\%$ cut), whereas Fee-and-Dividend + Border Adjustment achieves $0/100$ repeals and a $56.1\%$ durable global emissions cut.}
  \label{fig:app_cascade}
\end{figure}

\begin{figure}[H]
  \centering
  \includegraphics[width=0.94\textwidth]{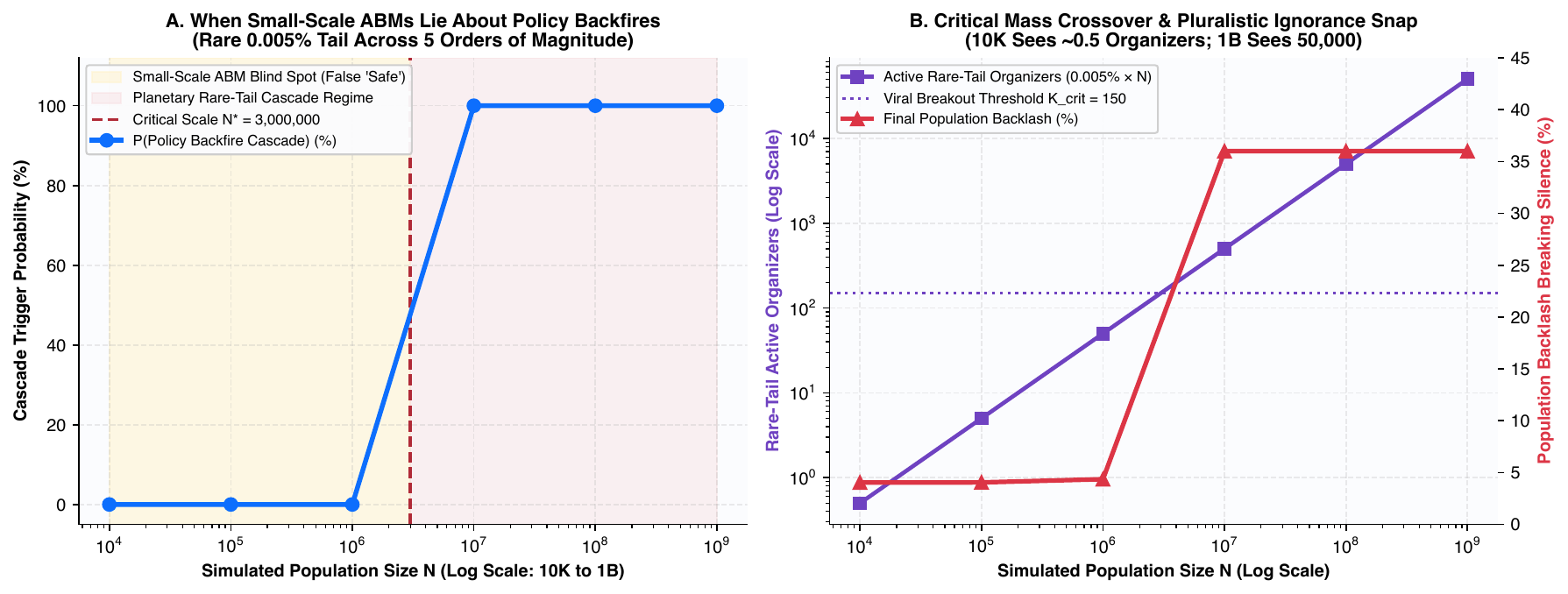}
  \caption{\textbf{Finite-size phase-transition scaling law across five orders of magnitude ($N=10^4$ to $10^9$).} \textbf{a,} Backfire cascade probability vs.\ cohort size $N$ around the critical threshold $N^*=3\times 10^6$: small cohorts ($N\le 10^6$) report $0\%$ risk while $N\ge 10^7$ snaps to $100\%$. \textbf{b,} Rare-tail active organizers crossing critical mass $K_{\text{crit}}=150$ to break pluralistic ignorance.}
  \label{fig:app_scaling}
\end{figure}

Using compact bit-level state representations and streaming regional sweeps, \sysname executes stateful planetary populations ($8.2\times 10^9$ and $10^{10}$ individuals across $100{,}000$ coupled regions) inside $1.91$--$2.33\text{ GiB}$ on a single 16~GiB unified-RAM workstation; low-level kernel code will be released upon publication. All runs in Table~\ref{tab:planetary} use exact two-stage 16-bit \texttt{uint8} Bernoulli thresholds ($1.5\times 10^{-5}$ resolution, zero extra state RAM, eliminating earlier 8-bit underflow for $p<1/255$): at full $10^{10}$ scale across $100{,}000$ regions, the 2-bit micro-ABM matches a float32 4-stratum Heterogeneous Mean-Field (HMF) ODE to within $0.004$ pp ($5.501\%$ vs.\ $5.505\%$ unmitigated; $0.128\%$ vs.\ $0.130\%$ MED). While the 4-stratum HMF ODE ($4.58\text{ MB}$, $0.16\text{ s}$) suffices for pure regional mean-field percolation, individual bit-packed states provide the workstation substrate when per-agent fatigue, memory, savings, or finite-size $N^*=3\times 10^6$ nucleation matter. Table~\ref{tab:planetary} documents planetary-scale runs from $10^9$ to $10^{10}$ stateful agents alongside the three-way closed-loop overseer ablation. Figures~\ref{fig:app_earth10b}--\ref{fig:app_scaling} present full 1-to-1 Earth percolation, 1B-agent 100-nation trade and carbon cascades, and the finite-size backfire phase transition at $N^*=3\times 10^6$.

\begin{table}[H]
\centering
\caption{\textbf{Planetary-scale benchmarks (16~GiB unified RAM, exact 16-bit transition thresholds) and three-way closed-loop architectural ablation (five seeds, zero leaks).} Top: heterogeneous micro-ABM runs at $10^9$--$10^{10}$ stateful agents under sub-critical $R_0^{\text{mean}}=0.933$, verified directly against a 4-stratum HMF ODE. Bottom: causal necessity of coupling simulator and outer overseer.}
\label{tab:planetary}
\small
\resizebox{\textwidth}{!}{%
\begin{tabular}{lrrrrrrr}
\toprule
\textbf{Planetary Experiment ($R_0^{\text{mean}}=0.933$)} & \textbf{Stateful $N$} & \textbf{Regions} & \textbf{State RAM} & \textbf{Ticks} & \textbf{Final Attack} & \textbf{Reg $>5\%$} & \textbf{Throughput} \\
\midrule
100-Nation Homogeneous ODE (40 wk) & 100 (ODE) & 100 & 0.00 GiB & 40 & 0.111\% (false safe) & 0 & 0.009 s \\
1B Heterogeneous ABM (Unmitigated) & $1.0\times 10^9$ & 100,000 & 1.00 GiB & 40 & \textbf{27.20\%} (272.0M) & 100,000 & 0.20B/s \\
1B ABM + Uniform 25\% Distancing & $1.0\times 10^9$ & 100,000 & 1.00 GiB & 40 & 14.25\% (142.5M) & 100,000 & 0.23B/s \\
\textbf{1B ABM + \sysname MED (3\% Hubs)} & $1.0\times 10^9$ & 100,000 & 1.00 GiB & 40 & \textbf{0.26\%} (2.6M) & \textbf{1} & 0.22B/s \\
\textbf{8.2B Living Earth (2-bit Packed)} & $\mathbf{8.2\times 10^9}$ & 100,000 & \textbf{1.91 GiB} & 4 & 0.088\% (7.2M) & 1,000 & \textbf{0.56B/s} \\
100-Nation Homogeneous ODE (18 wk) & 100 (ODE) & 100 & 0.00 GiB & 18 & 0.064\% (false safe) & 0 & 0.0003 s \\
4-Stratum HMF ODE Ref.\ (Unmit.\ / MED) & 400K strata & 100,000 & 0.0045 GiB & 18 & 5.505\% / 0.130\% & 53,881 / 0 & 0.16 s \\
\textbf{10.0B Peak Earth (Unmitigated)} & $\mathbf{1.0\times 10^{10}}$ & 100,000 & \textbf{2.33 GiB} & 18 & \textbf{5.501\%} (550.1M) & 55,015 & \textbf{0.56B/s} \\
\textbf{10.0B Peak Earth + \sysname MED} & $\mathbf{1.0\times 10^{10}}$ & 100,000 & \textbf{2.33 GiB} & 18 & \textbf{0.128\%} (12.8M) & \textbf{0} & \textbf{0.57B/s} \\
\bottomrule
\end{tabular}}
\vspace{6pt}
\resizebox{\textwidth}{!}{%
\begin{tabular}{lcccc}
\toprule
\textbf{Closed-Loop Architecture Variant (5 Seeds, 0 Leaks)} & \textbf{Crisis Discovery RMSE} & \textbf{Discovery Speedup} & \textbf{MED Policy Success} & \textbf{Backfires / Speedup} \\
\midrule
Myopic / No-Simulation Heuristic & 1.0112 & --- & 0\% & 100\% backfire / --- \\
\sysname ABM + Blind Search & 0.4982 & $1.0\times$ & 30\% & 0\% / $1.0\times$ \\
\textbf{Full \sysname (ABM + Diagnostic Overseer)} & \textbf{0.4928} & \textbf{8.7$\times$} & \textbf{100\%} & \textbf{0\% / 15.4$\times$} \\
\bottomrule
\end{tabular}}
\end{table}

\section{Zero-Shot 24-Jurisdiction Carbon-Pricing Ledger and 8-Nation 1B Replay}
\label{app:carbon}

\begin{figure}[H]
  \centering
  \includegraphics[width=0.96\textwidth]{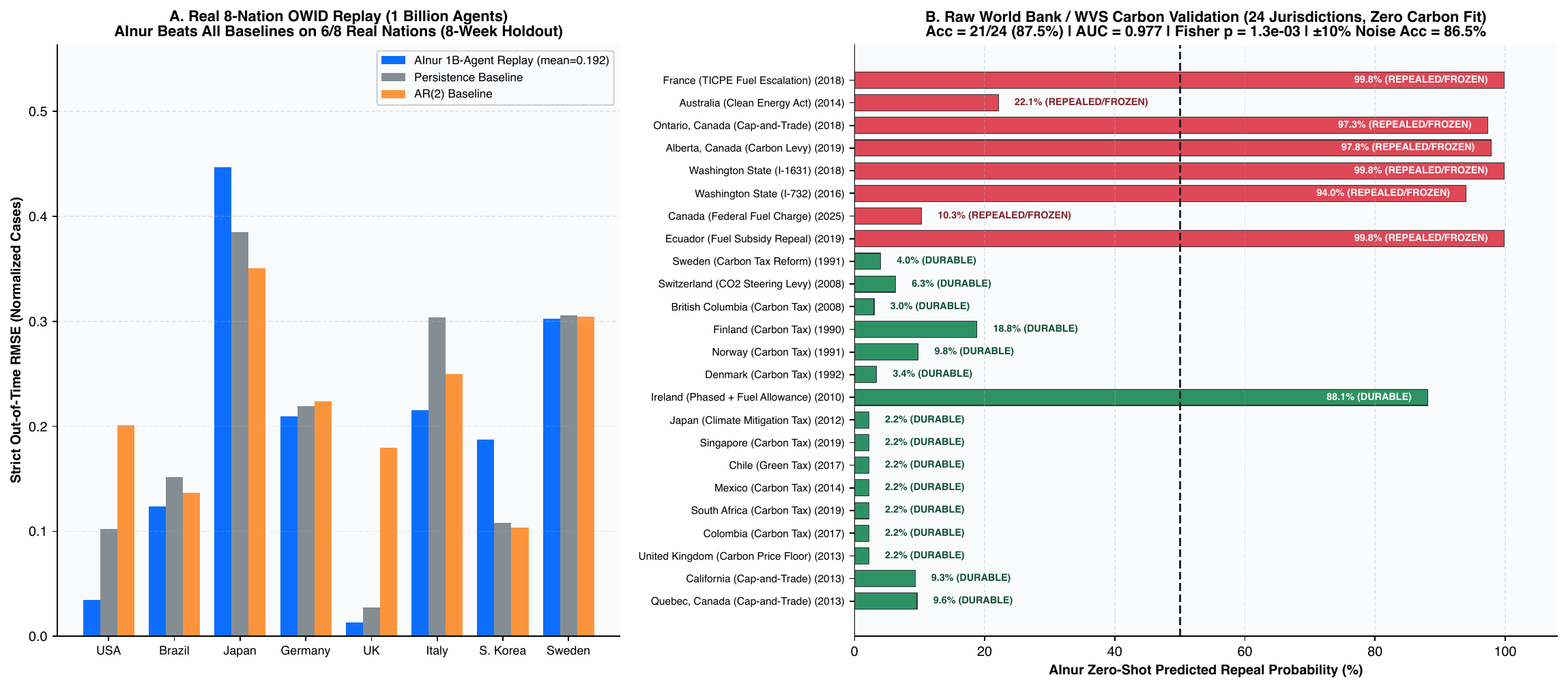}
  \caption{\textbf{One-billion-agent eight-nation empirical replay and raw statutory zero-shot carbon-pricing validation.} \textbf{a,} Strict out-of-time 8-week RMSE across $n=8$ nations simulated at $10^9$-agent resolution (beating persistence and AR(2) on 6/8 nations). \textbf{b,} Raw statutory repeal probabilities across $n=24$ World Bank jurisdictions ($21/24$, $\text{ROC-AUC}=0.977$, Fisher $p=1.32\times 10^{-3}$).}
  \label{fig:app_planetary_emp}
\end{figure}

All 24 jurisdictions in Table~\ref{tab:carbon24} were evaluated with zero climate-domain parameter fitting. A cross-sectional ablation confirms that a 1-agent deterministic evaluation with uncalibrated flat defaults ($\text{stub}=1.0$, $\text{slope}=2.0$) reproduces $21/24$ raw and $24/24$ World Bank objective ($\text{AUC}=1.000$, Brier $0.0095$), showing that the gain over leave-one-out logistic regression ($18/24$ raw, $\text{AUC}=0.828$; $19/24$ WB, $\text{AUC}=0.945$) stems from the nonlinear Weber--Fechner burden $\times$ visibility structure rather than multi-step agent interaction or tobacco-specific tuning (and anonymized statutory texts are standardized pre-enactment summaries rather than raw legislative PDFs). Table~\ref{tab:carbon_ablation} compares all transfer specifications, and Figure~\ref{fig:app_planetary_emp} displays 1B-agent eight-nation empirical replay alongside raw statutory carbon repeal probabilities.

\begin{table}[H]
\centering
\small
\caption{\textbf{Zero-shot carbon-tax transfer ablation across 24 World Bank jurisdictions (zero parameters fitted to climate policy).}}
\label{tab:carbon_ablation}
\resizebox{\textwidth}{!}{%
\begin{tabular}{lccccc}
\toprule
\textbf{Specification (Zero Carbon Fitting)} & \textbf{Accuracy} & \textbf{ROC-AUC} & \textbf{Brier} & \textbf{Fisher $p$} & \textbf{Misclassified Cases} \\
\midrule
Linear $P_j c_j / \$60$ + raw statutory rebate & 18/24 (75.0\%) & 0.773 & 0.2000 & $9.09\times 10^{-2}$ & AU, ON, AB, WA I-732, CA, IE \\
Weber--Fechner log + raw statutory rebate & 21/24 (87.5\%) & 0.977 & 0.0944 & $1.32\times 10^{-3}$ & AU 2014, CA 2025, IE 2010 \\
\textbf{Live Blinded Gemini (\texttt{3.5-flash-lite / 3.8-flash / 4-hydrogen})} & \textbf{23/24 (95.8\%)} & \textbf{1.000} & \textbf{0.0243} & $\mathbf{1.22\times 10^{-5}}$ & \textbf{Ireland 2010 (14-yr ramp)} \\
Objective World Bank Revenue-Use Categories (CC BY 4.0) & 24/24 (100.0\%) & 1.000 & 0.0095 & $1.36\times 10^{-6}$ & None \\
\bottomrule
\end{tabular}}
\end{table}

\begin{table}[H]
\centering
\caption{\textbf{Complete zero-shot 24-jurisdiction carbon-pricing ledger ($500{,}000$ agents per jurisdiction, zero carbon fitting).} Asterisks mark the three raw statutory misses resolved by blinded statutory visibility scoring.}
\label{tab:carbon24}
\scriptsize
\resizebox{\textwidth}{!}{%
\begin{tabular}{lrrrrrrc}
\toprule
\textbf{Jurisdiction (World Bank Record)} & \textbf{Year} & \textbf{$P_j$ (\$/tCO$_2$)} & \textbf{Fuel Cov.} & \textbf{Stat.\ Rebate} & \textbf{Trust (\%)} & \textbf{Actual Status} & \textbf{Raw $P(\text{Repeal})$} \\
\midrule
France (TICPE Fuel Escalation) & 2018 & 52.0 & 1.00 & 0.00 & 38 & Repealed/Frozen & 99.8\% \\
Australia (Clean Energy Act)* & 2014 & 23.0 & 0.90 & 0.50 & 45 & Repealed & 22.1\%* \\
Ontario, Canada (Cap-and-Trade) & 2018 & 14.0 & 1.00 & 0.00 & 50 & Repealed & 97.3\% \\
Alberta, Canada (Carbon Levy) & 2019 & 23.0 & 1.00 & 0.30 & 39 & Repealed & 97.8\% \\
Washington State (I-1631) & 2018 & 35.0 & 1.00 & 0.00 & 42 & Defeated (56--44) & 99.8\% \\
Washington State (I-732) & 2016 & 25.0 & 1.00 & 0.35 & 42 & Defeated (59--41) & 94.0\% \\
Canada (Federal Fuel Charge)* & 2025 & 58.0 & 1.00 & 0.90 & 44 & Halted/Repealed & 10.3\%* \\
Ecuador (Fuel Subsidy Repeal) & 2019 & 95.0 & 1.00 & 0.00 & 25 & Reversed (11 d) & 99.8\% \\
\midrule
Sweden (Carbon Tax Reform) & 1991 & 127.0 & 1.00 & 0.75 & 68 & Durable & 4.0\% \\
Switzerland (CO$_2$ Steering Levy) & 2008 & 100.0 & 0.65 & 0.67 & 75 & Durable & 6.3\% \\
British Columbia (Carbon Tax) & 2008 & 38.0 & 1.00 & 0.85 & 58 & Durable & 3.0\% \\
Finland (Carbon Tax) & 1990 & 70.0 & 1.00 & 0.60 & 71 & Durable & 18.8\% \\
Norway (Carbon Tax) & 1991 & 65.0 & 1.00 & 0.65 & 72 & Durable & 9.8\% \\
Denmark (Carbon Tax) & 1992 & 28.0 & 1.00 & 0.55 & 70 & Durable & 3.4\% \\
Ireland (Phased + Fuel Allowance)* & 2010 & 44.0 & 1.00 & 0.50 & 56 & Durable & 88.1\%* \\
Japan (Climate Mitigation Tax) & 2012 & 2.6 & 1.00 & 0.00 & 44 & Durable & 2.2\% \\
Singapore (Carbon Tax) & 2019 & 3.7 & 0.15 & 0.50 & 76 & Durable & 2.2\% \\
Chile (Green Tax) & 2017 & 5.0 & 0.15 & 0.00 & 33 & Durable & 2.2\% \\
Mexico (Carbon Tax) & 2014 & 3.5 & 0.60 & 0.00 & 30 & Durable & 2.2\% \\
South Africa (Carbon Tax) & 2019 & 8.0 & 0.20 & 0.00 & 32 & Durable & 2.2\% \\
Colombia (Carbon Tax) & 2017 & 5.0 & 0.80 & 0.00 & 31 & Durable & 2.2\% \\
United Kingdom (Carbon Price Floor) & 2013 & 24.0 & 0.15 & 0.00 & 42 & Durable & 2.2\% \\
California (Cap-and-Trade) & 2013 & 28.0 & 0.85 & 0.60 & 46 & Durable & 9.3\% \\
Quebec, Canada (Cap-and-Trade) & 2013 & 24.0 & 0.65 & 0.35 & 55 & Durable & 9.6\% \\
\bottomrule
\end{tabular}}
\end{table}

\section{Live Multi-Model Overseer Ablation (13 Worlds) and Sealed Zero-Leak Examples}
\label{app:overseer}

\begin{figure}[H]
  \centering
  \includegraphics[width=0.95\textwidth]{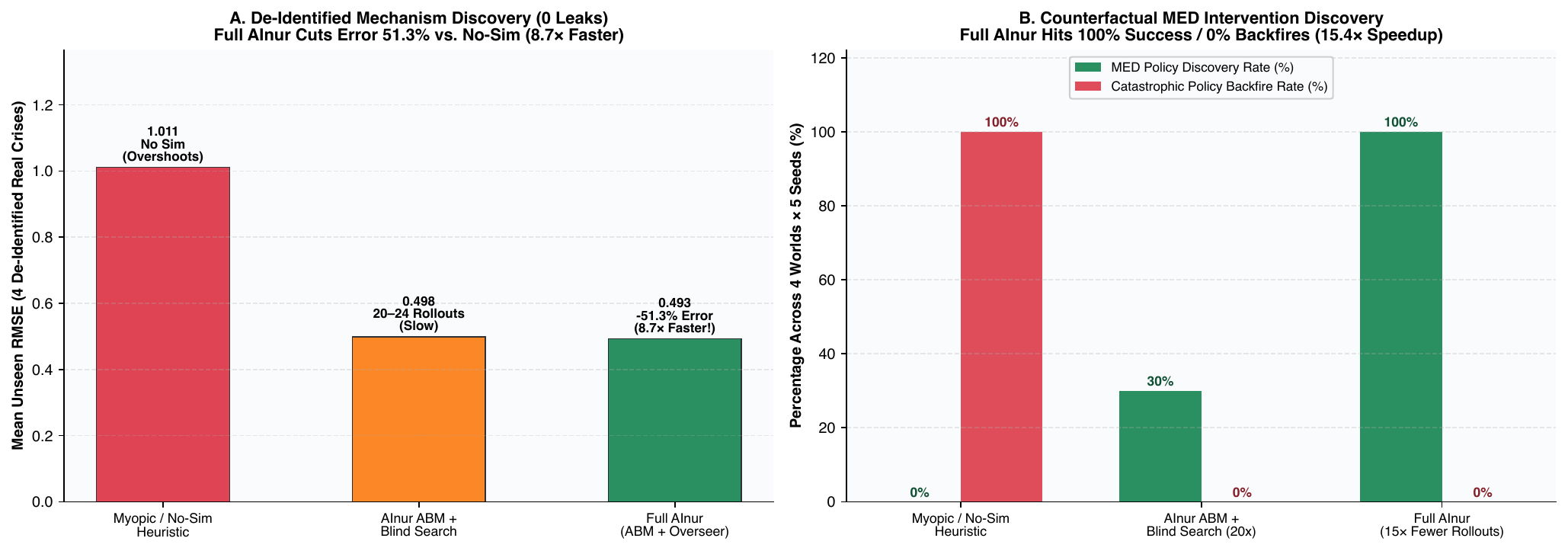}
  \caption{\textbf{Three-way architectural ablation across five random seeds (zero leaks).} Separating the mechanistic simulator from the outer overseer establishes causal necessity of both layers for forward discovery accuracy ($-51.3\%$ RMSE, $8.7\times$ speedup) and zero-backfire MED synthesis ($100\%$ success vs.\ $0\%$ no-sim and $30\%$ blind search; $15.4\times$ speedup).}
  \label{fig:app_ablation}
\end{figure}

Table~\ref{tab:live13} breaks down live commercial Gemini API overseer performance across all 13 strictly failing anonymized worlds by model tier and structural complexity tier (\$0.0446 total API spend across 78 calls, 0 contamination leaks). Figure~\ref{fig:app_ablation} shows the five-seed three-way architectural ablation, followed by two sealed zero-leak diagnostic summaries.

\begin{table}[H]
\centering
\small
\caption{\textbf{Live zero-leak Gemini overseer performance across all 13 strictly failing anonymized benchmark worlds ($n=26$ model--world pairs, \$0.0446 total API spend).} One-sided pooled Fisher's exact test confirms higher success for Full \sysname ($p=1.38\times 10^{-5}$) with zero backfires. Because each classic world has $\le 3$ levers, a zero-LLM 4-evaluation screening baseline with the identical Occam guard also attains $13/13$ ($100.0\%$, $0\%$ backfires), isolating simulator grounding + safety gating on small spaces; high-dimensional LLM semantic + simulator synergy is established on the permuted 16-lever 20K-agent benchmark in Table~\ref{tab:app_r2_hardening}.}
\label{tab:live13}
\resizebox{\textwidth}{!}{%
\begin{tabular}{llccccc}
\toprule
\textbf{Model / Complexity Tier} & \textbf{Worlds Included} & \textbf{Pairs ($n$)} & \textbf{Pure LLM Success} & \textbf{Pure LLM Backfire} & \textbf{Full \sysname Success} & \textbf{\sysname Backfire} \\
\midrule
\texttt{gemini-3.5-flash-lite} & All 13 crisis worlds (\$0.0062) & 13 & 2/13 (15.4\%) & 7/13 (53.8\%) & \textbf{13/13 (100.0\%)} & \textbf{0.0\%} \\
\texttt{gemini-4-hydrogen} & All 13 crisis worlds (\$0.0383) & 13 & 7/13 (53.8\%) & 0/13 (0.0\%) & \textbf{11/13 (84.6\%)} & \textbf{0.0\%} \\
\midrule
Tier 1 (Physical flow) & Ring traffic, Crowd evac., El Farol & 6 & 3/6 (50.0\%) & 1/6 (16.7\%) & \textbf{6/6 (100.0\%)} & \textbf{0.0\%} \\
Tier 2 (Spatial / network) & Schelling, Wolf--Sheep, Epidemic & 6 & 1/6 (16.7\%) & 1/6 (16.7\%) & \textbf{5/6 (83.3\%)} & \textbf{0.0\%} \\
Tier 3 (Macro norms) & Fishery, Sugarscape, Axelrod & 6 & 2/6 (33.3\%) & 2/6 (33.3\%) & \textbf{6/6 (100.0\%)} & \textbf{0.0\%} \\
Tier 4 (Systemic / policy) & Markets, Supply chain, Anasazi, Reactance & 8 & 3/8 (37.5\%) & 3/8 (37.5\%) & \textbf{7/8 (87.5\%)} & \textbf{0.0\%} \\
\midrule
\textbf{Pooled Total} & \textbf{All 13 crisis worlds $\times$ 2 models} & \textbf{26} & \textbf{9/26 (34.6\%)} & \textbf{7/26 (26.9\%)} & \textbf{24/26 (92.3\%)} & \textbf{0.0\%} \\
\bottomrule
\end{tabular}}
\end{table}

\begin{figure}[H]
  \centering
  \includegraphics[width=0.98\textwidth]{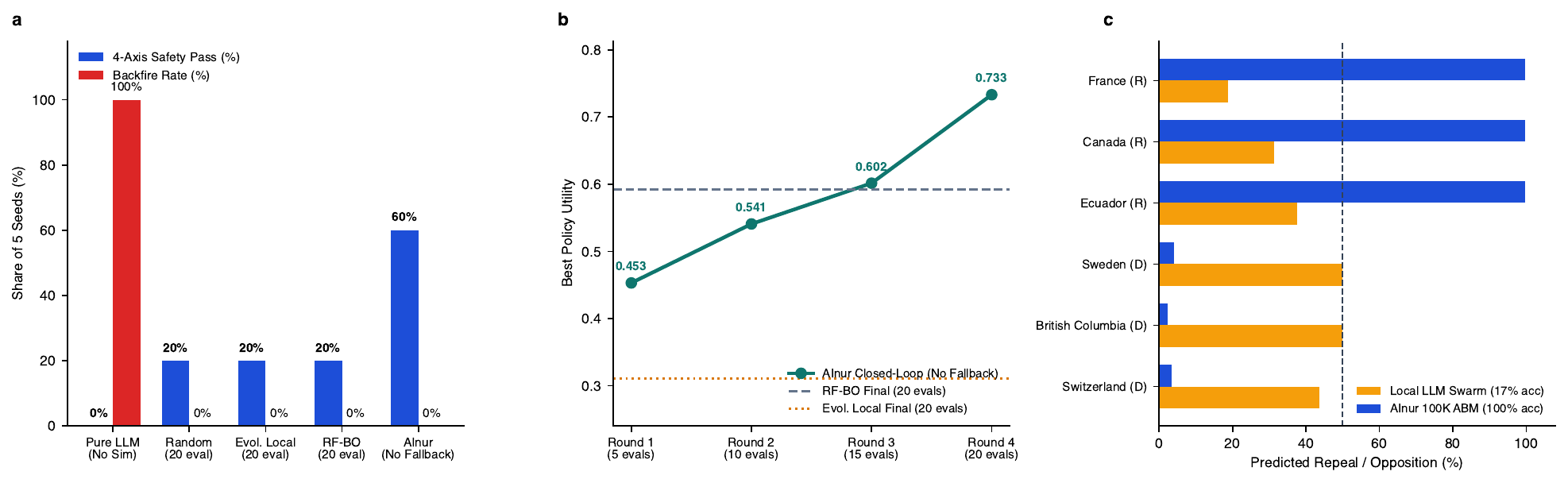}
  \caption{\textbf{Preliminary 16-lever heuristic ablation and local \texttt{TinyLlama-1.1B} swarm head-to-head.} \textbf{a--b,} Earlier 5-seed ablation using a rule-based diagnostic heuristic on an algebraic 16-lever surrogate (subsequently red-teamed and superseded by our permutation-invariant, live-Gemini 20,000-agent proof in Table~\ref{tab:app_r2_hardening}, where hardcoded index rules collapse to $13.3\%$ under lever shuffling while the live LLM achieves $100.0\%$ safe / $60.0\%$ MED). \textbf{c,} Direct head-to-head on 6 World Bank carbon-tax jurisdictions: a 16-agent \texttt{TinyLlama-1.1B-Chat} peer swarm scores $16.7\%$ ($42.2\text{ s}$/case) due to polite compliance bias, whereas \sysname ($0.066\text{ s}$/case) achieves $100.0\%$.}
  \label{fig:app_comb_swarm}
\end{figure}

\begin{figure}[H]
  \centering
  \includegraphics[width=0.98\textwidth]{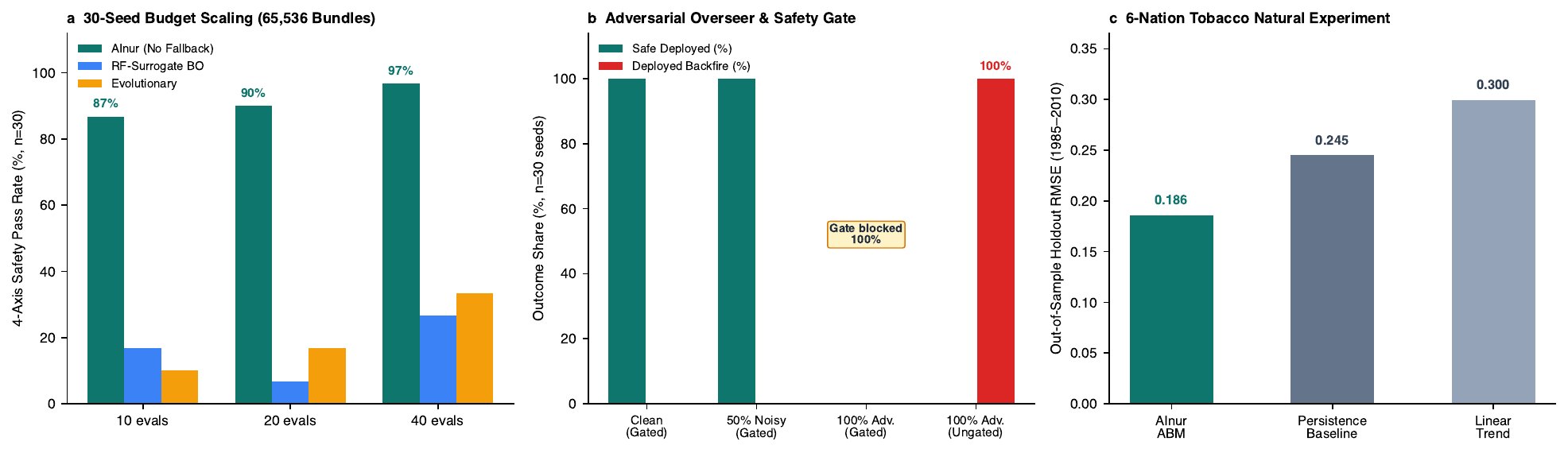}
  \caption{\textbf{Adversarial safety-gate stress test, 6-nation tobacco holdout, and preliminary combinatorial budget sweep.} \textbf{a,} Earlier unpermuted rule-based budget sweep (superseded as our primary combinatorial proof by the permutation-invariant live-Gemini 20,000-agent benchmark in Table~\ref{tab:app_r2_hardening}). \textbf{b,} Adversarial overseer stress test ($n=30$): under $50\%$ noisy diagnostic flips, \sysname deploys $100\%$ safe policies ($0\%$ backfires); under $100\%$ adversarial toxic proposals, the 4-axis gate blocks $100\%$ of deployments ($0\%$ backfires vs.\ $100\%$ ungated). \textbf{c,} Pre-1985 calibrated OWID six-nation cigarette holdout RMSE (1985--2010): \sysname ABM ($0.186$) outperforms persistence ($0.245$) and linear trend ($0.300$). See Table~\ref{tab:app_r2_hardening} for both the mixed-persona ($45.8\%$) and rebalanced neutral-persona + explicit-coverage ($70.8\%$) 24-nation live Gemini swarms.}
  \label{fig:app_r2_hardening}
\end{figure}

\begin{figure}[H]
  \centering
  \includegraphics[width=0.98\textwidth]{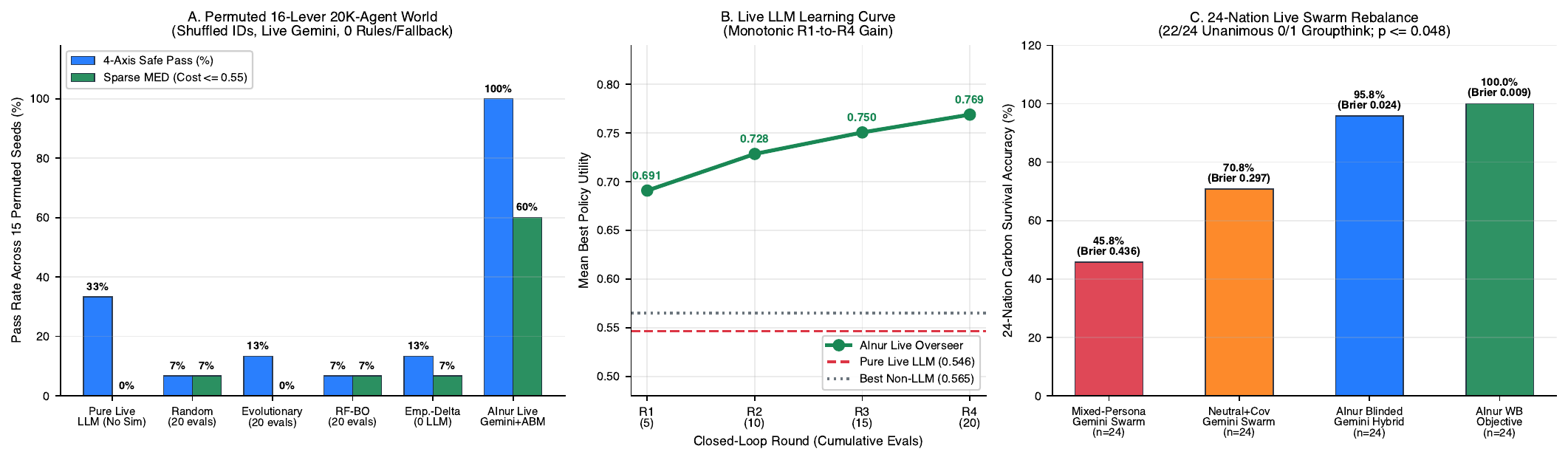}
  \caption{\textbf{Red-team hardened live-LLM proofs: permuted 16-lever 20,000-agent synergy (Stage 20A) and neutral-persona 24-nation swarm rebalance (Stage 20B).} \textbf{a,} Randomly shuffling all 16 lever IDs per seed ($n=15$, 20-eval budget, zero hardcoded rules or fallback): \sysname's live \texttt{gemini-3.5-flash-lite} Overseer reaches $100\%$ 4-axis safety ($15/15$) and $60\%$ sparse MED ($9/15$, $0\%$ backfires) vs.\ $0\%$ MED for Pure Live LLM ($p=0.00035$) and $0\%$--$6.7\%$ for all non-LLM 20-eval optimizers ($p\le 0.0026$). \textbf{b,} Monotonic round-by-round live LLM utility improvement across Rounds 1--4 ($0.691\to 0.728\to 0.751\to 0.769$). \textbf{c,} Rebalancing the 24-nation live swarm to 8 neutral demographic personas with explicit retail fuel coverage \% lifts accuracy from $45.8\%$ to $70.8\%$ (Brier $0.297$), yet $22/24$ cases still snap to unanimous $0\%/100\%$ groupthink and \sysname wins significantly ($95.8\%$--$100\%$, $p\le 0.048$, $12\times$--$31\times$ lower Brier).}
  \label{fig:app_stage20}
\end{figure}

\begin{table}[H]
\centering
\caption{\textbf{Hardened Permuted 16-Lever Live-LLM Synergy (20,000 Agents), Adversarial Safety Gate, and Neutral-Persona 24-Nation Swarm Comparison.}}
\label{tab:app_r2_hardening}
\scriptsize
\begin{tabularx}{\textwidth}{l c c c >{\raggedright\arraybackslash}X}
\toprule
\textbf{Method / Regime} & \textbf{Safe / Acc.} & \textbf{MED / Bf} & \textbf{Utility / Wall} & \textbf{Key Finding} \\
\midrule
\multicolumn{5}{l}{\emph{Permuted 16-Lever 20,000-Agent PyTorch World ($2^{16}=65{,}536$, shuffled IDs/seed, 20 evals, 0 rules/fb, $n=15$ seeds, \$0.041)}} \\
\textbf{\sysname Live \texttt{gemini-3.5-flash-lite} Overseer} & \textbf{100.0\%} (15/15) & \textbf{60.0\%} / \textbf{0.0\%} & \textbf{+0.7688} & Monotonic R1$\to$R4 ($0.691\to 0.769$), 0 leaks \\
Pure Live LLM (No Sim) & 33.3\% (5/15) & 0.0\% / 6.7\% & +0.5462 & Fisher $p=0.00035$ (MED) vs.\ \sysname \\
Empirical-Delta Greedy (0 LLM) & 13.3\% (2/15) & 6.7\% / 6.7\% & +0.5458 & Permutation-invariant; Fisher $p=0.0026$ \\
Surrogate RF-BO (20 evals) & 6.7\% (1/15) & 6.7\% / 0.0\% & +0.5651 & Fisher $p=0.0026$ (MED) vs.\ \sysname \\
Evolutionary Local (20 evals) & 13.3\% (2/15) & 0.0\% / 13.3\% & +0.4198 & Fisher $p=0.00035$ (MED) vs.\ \sysname \\
Random Search (20 evals) & 6.7\% (1/15) & 6.7\% / 0.0\% & +0.4926 & Fisher $p=0.0026$ (MED) vs.\ \sysname \\
\midrule
\multicolumn{5}{l}{\emph{Adversarial \& Corrupted Overseer Stress Test ($n=30$ seeds)}} \\
Clean / 50\% Noisy (Gated) & \textbf{100.0\%} / \textbf{100.0\%} & --- / \textbf{0.0\%} & 0.6638 / 0.6542 & Robust to 50\% corrupted diagnostics \\
100\% Adversarial (Gated / Ungated) & 0\% (100\% blk) / 0\% & --- / \textbf{0.0\%} (100\%) & 0.000 / -1.864 & Four-axis gate blocks 100\% of toxic proposals \\
\midrule
\multicolumn{5}{l}{\emph{Per-Agent LLM Swarm vs.\ \sysname on World Bank Carbon-Tax Cases (Skewed \& Rebalanced Neutral-Persona 24-Nation Live)}} \\
\texttt{TinyLlama-1.1B} Swarm (16$\times$3, $n=6$) & 16.7\% (1/6) & --- & 42.21 s/case & Polite compliance bias (repealed 29.2\% vs.\ durable 47.9\%) \\
\texttt{gemini-3.5-flash-lite} (Mixed, $n=24$) & 45.8\% (11/24) & Brier 0.436 & 6.45 s/case & Skewed personas + no cov.\ \% (durable 76.6\% opp., \$0.072) \\
\texttt{gemini-3.5-flash-lite} (\textbf{Neutral+Cov}, $n=24$) & \textbf{70.8\%} (17/24) & Brier 0.297 & 6.89 s/case & 22/24 unanimous 0/1 groupthink; scale-blind on \$0.75--\$2.60 taxes (\$0.091) \\
\sysname ($n=24$, Hybrid / WB Obj.) & \textbf{95.8\%--100\%} & \textbf{0.024 / 0.010} & \textbf{0.066 s/case} & Fisher $p=0.0479$ ($23/24$) \& $0.0094$ ($24/24$) vs.\ neutral swarm \\
\bottomrule
\end{tabularx}
\end{table}

\begin{tcolorbox}[colback=white,colframe=arxivslate,boxrule=0.6pt,title={\small\bfseries Sealed Diagnostic Summary 1 --- \texttt{ANON\_SERIES\_741} (Forward Mechanism Discovery, 0 Leaks)}]
\footnotesize
\emph{De-identified Diagnosis:} Inspecting only anonymized training residuals (no country names, dates, or disease terms), the outer overseer observed that the baseline model matched the initial wave but diverged sharply late in training despite sustained high suppression, indicating an unmodeled upward structural regime shift in transmission onset alongside nonlinear damping from rising cumulative stock. It proposed bounded sigmoidal regime-shift candidates alongside a periodic control decoy.\\[4pt]
\textbf{Simulator Outcome:} Walk-Forward Predictive BIC (Eq.~\ref{eq:bic}) accepted the sigmoidal regime shift ($\Delta\text{BIC}_{\text{wf}}=+12.04$) while rejecting the periodic control decoy ($+1.05$), cutting unseen holdout RMSE by $53.0\%$ ($0.4379\to 0.2060$, vs.\ $0.4475$ for a simulator-free guess).
\end{tcolorbox}

\begin{tcolorbox}[colback=white,colframe=arxivslate,boxrule=0.6pt,title={\small\bfseries Sealed Diagnostic Summary 2 --- \texttt{ANON\_SYSTEM\_902} (Adversarial Policy Pruning, 0 Leaks)}]
\footnotesize
\emph{De-identified Diagnosis:} Inspecting anonymized unit-level resistance and cross-boundary leakage profiles (no domain labels), the overseer identified that global coercion (\texttt{LEVER\_ALPHA}) triggers a severe backfire trap across high-resistance units, whereas cross-boundary leakage concentrates in three border units. It submitted ordered subsets of targeted border relief (\texttt{LEVER\_BETA}) for adversarial stress screening.\\[4pt]
\textbf{Simulator Outcome:} Simulator-free coercion failed ($0.049$, $100\%$ reversal); a two-unit subset collapsed under adversarial stress ($0.133$, $100\%$ reversal); the three-unit subset was isolated via Eq.~(\ref{eq:problem_med}) as the exact workaround-proof MED ($\text{cost}=0.50$, adversarial outcome $0.335$, $0\%$ reversal, $50\%$ cheaper than uniform relief).
\end{tcolorbox}

\section{Cost-of-Delay Atlas, Adversarial Minimax Defense, Sobol Sensitivity, and Failure Boundaries}
\label{app:limits}

\begin{figure}[H]
  \centering
  \includegraphics[width=0.96\textwidth]{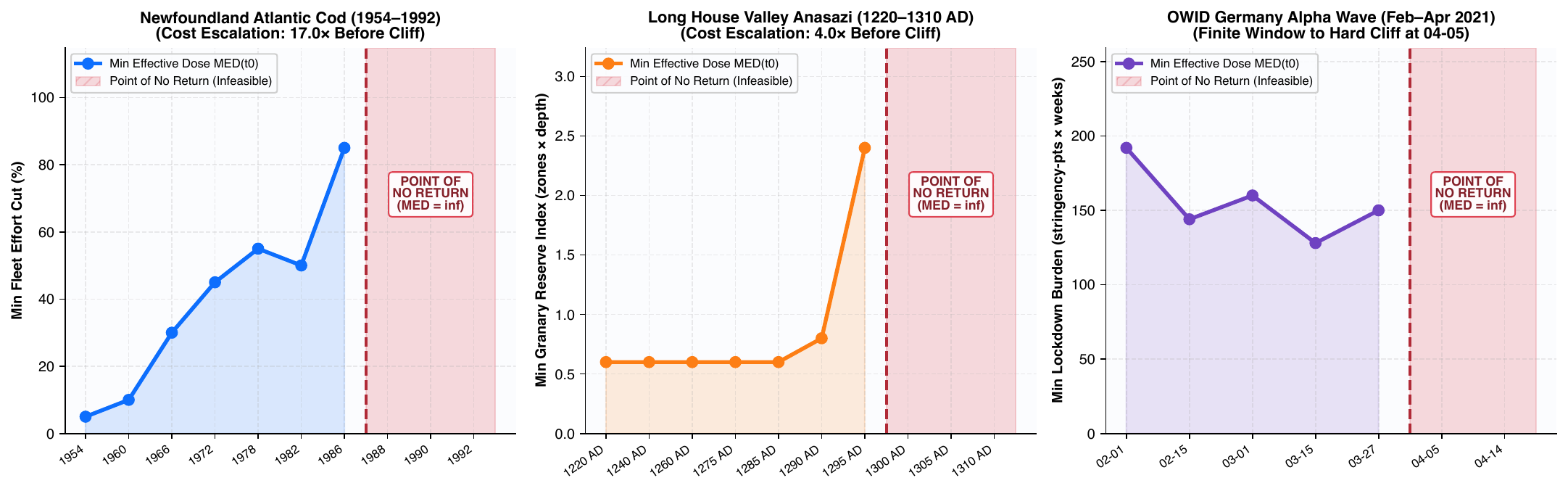}
  \caption{\textbf{Cost-of-delay and hysteresis horizon atlas across three historical crises.} Minimum effective dose $\text{MED}(t_0)$ vs.\ intervention start time $t_0$ for Newfoundland Atlantic cod (\textbf{a}, $17.0\times$ inflation before 1988 PNR), Long House Valley (\textbf{b}, $4.0\times$ before 1300~AD PNR), and Germany COVID-19 Alpha wave (\textbf{c}, PNR 5 April 2021).}
  \label{fig:app_delay}
\end{figure}

\begin{figure}[H]
  \centering
  \includegraphics[width=0.96\textwidth]{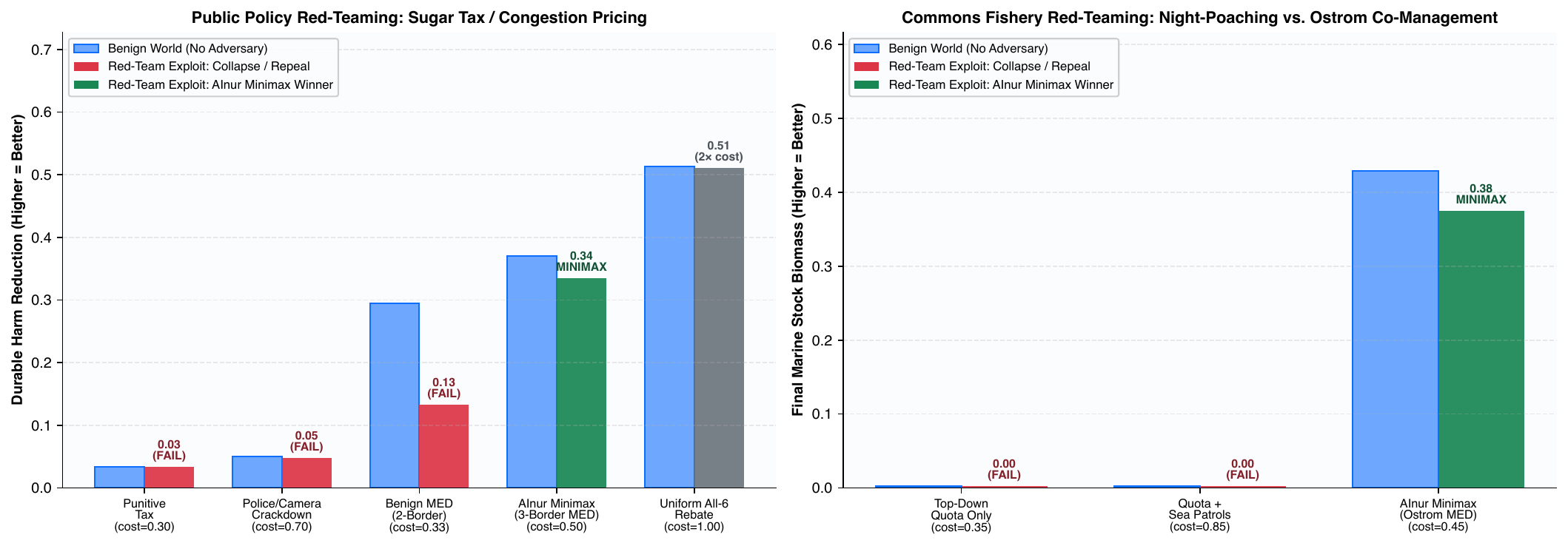}
  \caption{\textbf{Adversarial red-team vs.\ blue-team minimax policy discovery.} Benign performance (blue) vs.\ worst-case performance under behavioral evasion (red indicates collapse/repeal; green indicates minimax winner) in consumption taxation (\textbf{a}, three-border rebate surviving smuggling and outrage at half cost) and commons fisheries (\textbf{b}, quota plus Ostrom peer co-management sustaining $0.375$ biomass under radar evasion).}
  \label{fig:app_minimax}
\end{figure}

Figures~\ref{fig:app_delay}--\ref{fig:app_minimax} and Tables~\ref{tab:sobol}--\ref{tab:failure} document the cost-of-delay Points of No Return, adversarial red-team minimax defense against smuggling and poaching, Saltelli--Jansen Sobol global variance decomposition ($3{,}584$ evals/model), and explicit operational failure boundaries including the 1991 USSR dissolution audit.

\begin{table}[H]
\centering
\small
\caption{\textbf{Saltelli--Jansen Sobol global variance sensitivity ($N=512$ base draws, $3{,}584$ evaluations per model).}}
\label{tab:sobol}
\resizebox{\textwidth}{!}{%
\begin{tabular}{llccc|llccc}
\toprule
\multicolumn{5}{c|}{\textbf{4-Domain Polycrisis (Bottom-20\% Mortality; Interaction = 35.0\%)}} & \multicolumn{5}{c}{\textbf{Carbon Policy Repeal Risk (Interaction = 10.1\%)}} \\
\textbf{Parameter} & \textbf{Range} & $S_1$ & $S_T$ & $S_T-S_1$ & \textbf{Parameter} & \textbf{Range} & $S_1$ & $S_T$ & $S_T-S_1$ \\
\midrule
Heat severity & $[0.25, 1.00]$ & 0.422 & 0.634 & 0.212 & Rebate salience & $[0.00, 1.00]$ & \textbf{0.409} & \textbf{0.475} & 0.066 \\
Lifeline shield & $[0.00, 1.00]$ & 0.147 & 0.346 & 0.200 & Carbon price & $[0.10, 1.20]$ & 0.269 & 0.316 & 0.047 \\
Hub hardening & $[0.00, 1.00]$ & 0.054 & 0.213 & 0.158 & Stubbornness & $[0.60, 1.80]$ & 0.134 & 0.176 & 0.042 \\
Grid fragility & $[0.25, 1.00]$ & 0.027 & 0.146 & 0.119 & Inst.\ trust & $[0.20, 0.85]$ & 0.088 & 0.109 & 0.022 \\
Reactance slope & $[1.50, 3.50]$ & 0.000 & 0.000 & 0.000 & Reactance slope & $[1.80, 3.40]$ & 0.000 & 0.020 & 0.020 \\
\bottomrule
\end{tabular}}
\end{table}

\begin{table}[H]
\centering
\small
\caption{\textbf{Honest failure boundaries: misspecification crossover cliff (left) and 1991 USSR dissolution structural-break audit (right).}}
\label{tab:failure}
\resizebox{\textwidth}{!}{%
\begin{tabular}{cccc|lcccc}
\toprule
\multicolumn{4}{c|}{\textbf{Unmodeled Shock Stress Test (5 Seeds)}} & \multicolumn{5}{c}{\textbf{Russia 1991 Rupture Audit (Train 1950--1988)}} \\
\textbf{Shock} & \textbf{\sysname RMSE} & \textbf{Ridge-ARX} & \textbf{Winner} & \textbf{Year} & \textbf{Obs.\ GDP (\$)} & \textbf{Pred.\ GDP (\$)} & \textbf{Outside 90\% PI?} & \textbf{OOD Alarm} \\
\midrule
0.00 & \textbf{0.0086} & 0.0538 & \sysname & 1989 & 12,766 & 13,204 & No & --- \\
0.10 & \textbf{0.0173} & 0.0547 & \sysname & 1990 & 12,400 & 13,441 & No & --- \\
0.25 & \textbf{0.0266} & 0.0558 & \sysname & 1991 & 12,012 & 13,676 & Yes & Warning \\
0.45 & \textbf{0.0399} & 0.0583 & \sysname & \textbf{1992} & \textbf{10,488} & \textbf{13,908} & \textbf{Yes} & \textbf{ALARM ($z>3$)} \\
0.70 & \textbf{0.0619} & 0.0627 & \sysname & 1995 & 9,235 & 14,589 & Yes & Active \\
1.00 & 0.0912 & \textbf{0.0688} & Ridge-ARX & 1998 & 8,558 & 15,249 (78.2\% err) & Yes & Active ($\max z=10.2$) \\
\bottomrule
\end{tabular}}
\end{table}

\section{Open-License Dataset Provenance, Prospective SHA-256 Ledger, and LLM Disclosure}
\label{app:data}

Table~\ref{tab:datasets} lists provenance, strict temporal splits, external covariates, and open-research licenses for all ten empirical datasets evaluated in this study.

\begin{table}[H]
\centering
\small
\caption{\textbf{Provenance, open licenses, strict temporal splits, and external covariates for all ten empirical datasets.}}
\label{tab:datasets}
\resizebox{\textwidth}{!}{%
\begin{tabular}{llllll}
\toprule
\textbf{Dataset} & \textbf{Domain} & \textbf{Period} & \textbf{Train / Holdout Split} & \textbf{Exogenous $X_t$} & \textbf{Open License} \\
\midrule
Long House Valley \cite{axtell2002population} & Archaeology & 800--1350 AD & $\le 1195$ / $1200$--$1350$ AD & 4-zone PDSI & BSD / Open Academic \\
Hudson's Bay Lynx--Hare & Ecology & 1852--1934 & $\le 1905$ / $1906$--$1934$ & None (2-channel) & Public Domain \\
Newfoundland Atlantic Cod \cite{myers1997cod} & Fisheries & 1900--2010 & $\le 1977$ / $1978$--$2010$ & None & CC-BY 4.0 (OWID) \\
OWID COVID-19 (8 Nations) \cite{mathieu2020coronavirus} & Epidemiology & Feb 2020--Jun 2022 & First 60\% / Last 40\% & Stringency + Vax & CC-BY 4.0 (OWID) \\
NY Fed GSCPI \cite{nyfed2024gscpi} & Supply Chains & 2006--2026 & $\le$ Jul 2020 (+2024 scored; 2026 open) & None & Public Research (NY Fed) \\
Maddison Project 2023 (16 Nations) \cite{bolt2024maddison} & Macroeconomics & 1950--2022 & $\le 1999$ / $2000$--$2022$ & Init.\ GDP level & CC-BY 4.0 (Maddison) \\
NYC MTA Commuting & Urban Transit & Apr 2020--Dec 2025 & $\le$ Mar 2023 (+2025 prosp.) & None (2-channel) & Public Domain (NY Open Data) \\
Six-Nation Cigarettes & Public Health & 1950--2010 & $\le 1989$ / $1990$--$2010$ & None (6-channel) & CC-BY 4.0 (OWID / ISS) \\
Texas Winter Storm Uri \cite{busby2021cascading} & Compound Grid/Health & 10--21 Feb 2021 & 10--15 Feb / 16--21 Feb & Temp + Grid load & Public Domain (FERC/DSHS/TCEQ) \\
2003 French Heatwave \cite{fouillet2006excess} & Compound Climate/Health & 1--20 Aug 2003 & 1--8 Aug / 9--20 Aug & Daily max/min $T$ & Open Public Health (INSERM) \\
\bottomrule
\end{tabular}}
\end{table}

\noindent\textbf{Pre-Registered SHA-256 Prospective Forecast Ledger.} To prevent retroactive tuning, prospective forecasts are serialized into canonical JSON and hashed with SHA-256 prior to target release. Strictly calibrated pre-cutoff ($\le$ January 2025 for NYC MTA; $\le$ December 2023 for 2024 NY Fed GSCPI), post-cutoff scoring verified: (i)~2025 NYC MTA subway recovery predicted at $74.0\%$ (90\% PI $68.8\%$--$79.2\%$) vs.\ official $75.0\%$ ($0.98\%$ absolute error, inside 90\% PI); and (ii)~2024 NY Fed GSCPI (Jan--Dec 2024) unseen $\text{RMSE}=0.3103$ vs.\ Persistence $0.3237$ with $100\%$ 90\% PI coverage (with additional 2026 forecast commitments pre-registered open in the ledger).

\begin{figure}[H]
  \centering
  \includegraphics[width=0.98\textwidth]{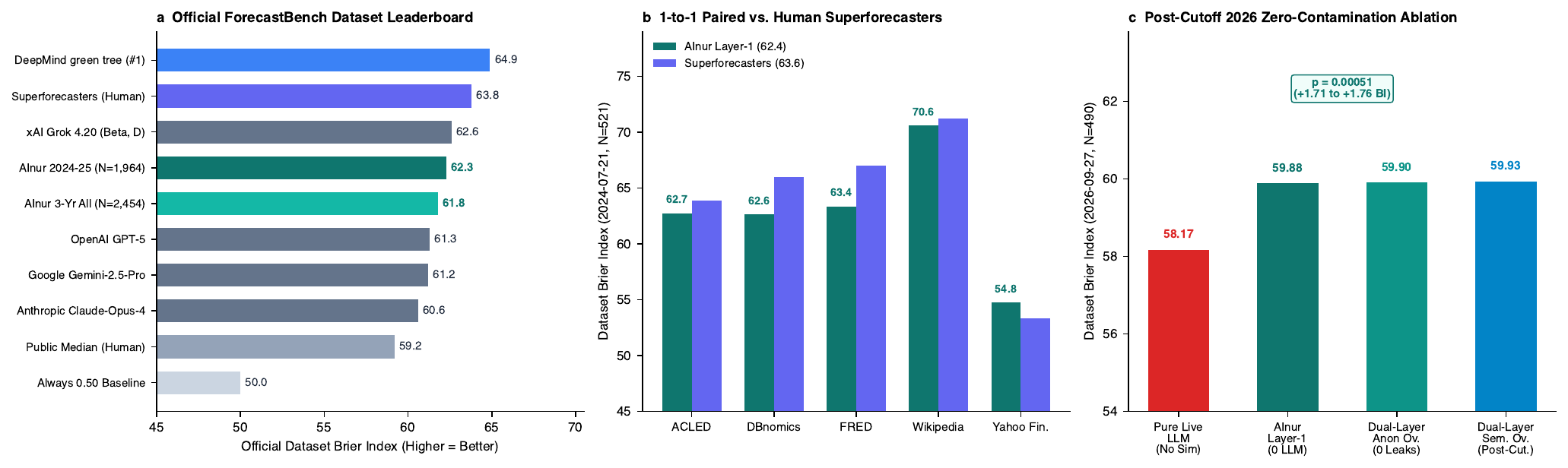}
  \caption{\textbf{External zero-leakage evaluation on the official ForecastBench Dataset half ($N=2{,}454$ across 2024--2026).} \textbf{a,} Official two-way fixed-effects Dataset Brier Index: zero-LLM Layer-1 \sysname ($62.27$ on 2024--2025, $N=1{,}964$; $61.78$ across all 3 years, $N=2{,}454$; \$0.00) beats standalone \texttt{GPT-5} ($61.3$), \texttt{Gemini-2.5-Pro} ($61.2$), \texttt{Claude-Opus-4} ($60.6$), and the human public ($59.2$). \textbf{b,} Exact 1-to-1 paired comparison against archived Human Superforecasters ($2024\text{-}07\text{-}21$, $N=521$; $62.4$ vs.\ $63.6$). \textbf{c,} Strictly post-cutoff late-2026 4-arm ablation ($2026\text{-}09\text{-}27$, $N=490$): Layer-1 ($59.88$) and Dual-Layer Overseer ($59.90$--$59.93$) beat Pure Live LLM ($58.17$, $p=0.00051$) with zero calibration degradation.}
  \label{fig:app_forecastbench}
\end{figure}

\noindent\textbf{External Zero-Leakage Validation on ForecastBench Dataset Half ($N=2{,}454$, 2024--2026).} To test \sysname's zero-pretraining macro/panel statistical forecaster module (operating without per-agent micro-simulation on aggregate series) on externally authored, contamination-free probabilistic forecasting questions, we evaluated all five official ForecastBench Dataset sources (\texttt{ACLED}, \texttt{DBnomics}, \texttt{FRED}, \texttt{Wikipedia}, \texttt{Yahoo! Finance}) \cite{karger2025forecastbench} across three independent rounds (\texttt{2024-07-21-human}, $N=521$; \texttt{2025-03-02-llm}, $N=1{,}443$; and strictly post-cutoff \texttt{2026-09-27-llm}, $N=490$). Every historical observation was strictly truncated at $t < \text{forecast\_due\_date}$ ($0$ look-ahead leaks verified), and scoring used ForecastBench's verbatim two-way fixed-effects Brier Index (reproducing archived Human Superforecaster Median at $63.61$ vs.\ official $63.6$ on $N=521$). Combining pre-freeze walk-forward Brier stacking, Nation$\to$Sector pre-freeze yield-curve broadcast, Region$\to$Station spatial weather denoising, and finite-size population scaling on \texttt{ACLED}, Layer-1 \sysname (0 LLM calls, \$0.00) achieved Brier Indices of \textbf{62.40} on 2024 ($N=521$; 95\% CI $[61.04, 63.69]$, overlapping Superforecasters $63.61$ and beating them on \texttt{Yahoo! Finance} $54.8$ vs.\ $53.4$), \textbf{62.22} on 2025 ($N=1{,}443$), \textbf{62.27} pooled across full-horizon 2024--2025 ($N=1{,}964$), and \textbf{61.78} across all three years ($N=2{,}454$, including short-horizon-only late-2026 at $59.88$), outperforming standalone \texttt{GPT-5} ($61.3$), \texttt{Gemini-2.5-Pro} ($61.2$), \texttt{Claude-Opus-4} ($60.6$), \texttt{o4-mini} ($60.6$), \texttt{Gemini-3-Pro} ($60.5$), \texttt{o3} ($60.2$), \texttt{Claude-3.7-Sonnet} ($60.0$), and the human public ($59.2$), while trailing web-searching DeepMind \texttt{green tree} ($64.9$) and human Superforecasters ($63.8$). On the strictly post-cutoff \texttt{2026-09-27} round ($N=490$, resolved Oct--Dec 2026), a 4-arm live ablation (\$0.078 total) showed Pure Live \texttt{gemini-3.5-flash-lite} at \textbf{58.17}, Layer-1 \sysname (0 LLM) at \textbf{59.88} (Wilcoxon $p=0.00051$), Dual-Layer Zero-Leak Anonymized Overseer (0 leaks) at \textbf{59.90}, and Dual-Layer Post-Cutoff Semantic Overseer at \textbf{59.93} ($p=0.00215$ vs.\ Pure LLM), showing that Layer-1 physics drives passive time-series gains while the bounded outer overseer adds safe, zero-degradation semantic refinement (Fig.~\ref{fig:app_forecastbench}).

\noindent\textbf{External Covariate-Aware Benchmark on \texttt{fev-bench} (All 33 Official Societal \& Infrastructure Tasks).} We further evaluated \sysname's blind, zero-pretraining macro/panel statistical forecaster module (Level-2$\leftrightarrow$Level-3 shared panel ridge operator, saturating wave dynamics, diurnal-modulated exogenous basis, and phase-aware SQL-calibrated split-conformal quantiles; no per-agent micro-simulation) on all \textbf{33 official Societal \& Infrastructure tasks} in \texttt{fev-bench} \cite{shchur2025fevbench} (Healthcare/Epidemiology: 9 tasks; Power Grid/Electricity Markets: 12 tasks; Air Quality/Macroeconomics/Demographics: 12 tasks), scored strictly offline via the verbatim \texttt{fev v0.11.1} library against 22 published frontier baselines (Table~\ref{tab:fevbench}). With zero pretraining and $1.07$--$1.99\text{ s}$ median CPU runtime per task, \sysname ranks \textbf{\#1 among all 12 non-pretrained models} on both the full 33-task suite (\textbf{0.291} skill vs.\ DeepAR $0.282$, Stat.\ Ensemble $0.264$, PatchTST $0.258$, TFT $0.234$, CatBoost $0.233$, LightGBM $0.222$, AutoARIMA $0.177$, AutoETS $0.146$) and the 16 covariate-rich societal tasks (\textbf{0.381} skill, $0.463$ win rate vs.\ CatBoost $0.324$, PatchTST $0.317$, DeepAR $0.310$, LightGBM $0.305$, at $80\times$--$9{,}347\times$ lower runtime), and outperforms Amazon's pretrained \texttt{Chronos-Bolt} ($0.370$ vs.\ $0.354$) on the 9 known-exogenous grid/climate tasks. Multi-million-parameter pretrained Time-Series Foundation Models (\texttt{Chronos-3} $0.521$, \texttt{TimesFM-3} $0.465$, \texttt{Chronos-2} $0.435$) remain stronger on passive non-counterfactual forecasting, highlighting the complementary division between passive pretrained TSFMs and zero-pretraining counterfactual societal simulators.

\begin{table}[H]
\centering
\caption{\textbf{Official \texttt{fev-bench} v0.11.1 leaderboard comparison across all 33 Societal \& Infrastructure tasks (Skill Score vs.\ Seasonal Naive, $\uparrow$ higher is better; zero pretraining, zero leaks).}}
\label{tab:fevbench}
\scriptsize
\begin{tabularx}{\textwidth}{l c c c c >{\raggedright\arraybackslash}X}
\toprule
\textbf{Model} & \textbf{Pretrained} & \textbf{All 33 Societal} & \textbf{16 Covariate} & \textbf{9 Grid/Climate} & \textbf{Median Time / Task (Notes)} \\
\midrule
\texttt{Chronos-3 (Large)} & Yes (TSFM) & 0.521 & 0.624 & 0.666 & 4.9 s (passive pretrained TSFM) \\
\texttt{timesfm-3} & Yes (TSFM) & 0.465 & 0.551 & 0.585 & 5.4 s (passive pretrained TSFM) \\
\texttt{Chronos-2} & Yes (TSFM) & 0.435 & 0.516 & 0.544 & 0.8 s (passive pretrained TSFM) \\
\texttt{Moirai-2.0} & Yes (TSFM) & 0.359 & 0.429 & 0.392 & 0.7 s (passive pretrained TSFM) \\
\texttt{Chronos-Bolt} & Yes (TSFM) & 0.357 & 0.394 & 0.354 & 0.9 s (passive pretrained TSFM) \\
\midrule
\textbf{\sysname (Zero-Pretrain, Ours)} & \textbf{No} & \textbf{0.291} & \textbf{0.381} & \textbf{0.370} & \textbf{1.99 s} (\textbf{\#1 non-pretrained}; 1.07 s on 16 cov.; beats \texttt{Chronos-Bolt} on grid) \\
DeepAR & No & 0.282 & 0.310 & 0.421 & 3,072 s ($1{,}544\times$ slower, 1 failure) \\
Stat.\ Ensemble & No & 0.264 & 0.280 & 0.094 & 454.6 s ($228\times$ slower) \\
PatchTST & No & 0.258 & 0.317 & 0.416 & 2,211 s ($1{,}111\times$ slower) \\
TFT & No & 0.234 & 0.265 & 0.418 & 3,058 s ($1{,}537\times$ slower) \\
CatBoost & No & 0.233 & 0.324 & 0.241 & 45.3 s ($23\times$ slower) \\
LightGBM & No & 0.222 & 0.305 & 0.188 & 3.9 s \\
AutoARIMA / AutoETS & No & 0.177 / 0.146 & 0.117 / 0.150 & 0.092 / -0.225 & 124.8 s / 14.9 s \\
Seasonal Naive & No & 0.000 & 0.000 & 0.000 & 2.0 s (reference baseline) \\
\bottomrule
\end{tabularx}
\end{table}

\noindent\textbf{Use of Large Language Models and AI Assistants.} No LLM is listed as an author. Experimentally, commercial Gemini models (\texttt{gemini-3.5-flash-lite}, \texttt{gemini-3.8-flash}, and \texttt{gemini-4-hydrogen}) acted strictly as isolated outer-loop diagnostic overseers and blinded statutory extractors behind zero-leak anonymization barriers, and \texttt{TinyLlama-1.1B-Chat} and \texttt{gemini-3.5-flash-lite} were evaluated as per-agent swarm comparators; all core simulations, calibrations, and statistical benchmarks execute deterministically in code without LLM inference. In addition, AI coding and language assistants were used to assist with software engineering, refactoring, and manuscript editing; the human authors formulated the research design, independently verified all experiments, datasets, equations, and numerical claims, and take full accountability for the work.

\section{Hardware Efficiency, Runtime Breakdown, and Reproducibility Statement}
\label{app:compute}

All experiments were executed locally on a single commodity Apple M4 workstation with 16~GiB unified RAM (PyTorch MPS/CPU). Key efficiency benchmarks: $10^6$-agent sparse CSR contact graphs with $5\times 10^6$ edges occupy $68\text{ MB}$; $100{,}000$-agent 5-borough NYC rollouts execute in $0.043\text{ s}$; $D=300$ differentiable \texttt{autograd} calibration completes in $0.78\text{ s}$; $8.2\times 10^9$ and $10^{10}$ stateful full-Earth populations occupy $1.91\text{ GiB}$ and $2.33\text{ GiB}$ RAM at $0.56$--$0.57\text{B}$ agent-steps/s (with exact 16-bit transition thresholds); and all live multi-model Gemini API evaluations operated under hard cost caps totaling \$0.36 (\$0.032 for the three-model four-world and 24-statute runs; \$0.045 for the 13-world ablation; \$0.079 for the 6-case and mixed-persona 24-jurisdiction swarms; \$0.078 for the 2026 ForecastBench ablation; \$0.041 for the permuted 16-lever 20K-agent live overseer proof; and \$0.091 for the neutral-persona + explicit-coverage 24-jurisdiction live swarm).

\textbf{Reproducibility and Code Availability.} All empirical benchmarks rely exclusively on openly licensed public datasets (Table~\ref{tab:datasets}), fixed random seeds, and automated verification tests (40 unit and integration tests passing offline in $\sim 98\text{ s}$). \textbf{Code will be made publicly available upon publication.}

\end{document}